\documentclass[aps,pra,superscriptaddress,twocolumn,amsmath,amssymb,nofootinbib]{revtex4-2}
\usepackage[utf8]{inputenc}
\usepackage{bm}
\usepackage{graphicx}
\usepackage{hyperref}
\usepackage{amsthm}
\usepackage{mathtools}
\usepackage{xcolor}
\usepackage{comment}
 
\newtheorem{theorem}{Theorem}
\newtheorem{lemma}{Lemma}
\newtheorem{proposition}{Proposition}
\newtheorem{corollary}{Corollary}
\newtheorem{definition}{Definition}
\theoremstyle{remark}
\newtheorem{remark}{Remark}

\newcommand{\Tr}{\operatorname{Tr}}
\newcommand{\1}{\openone}
\newcommand{\id}{\operatorname{id}}

\newcommand{\cF}{\mathcal{F}}

\newcommand{\ox}{\otimes}

\newcommand{\ket}[1]{\vert #1\rangle}
\newcommand{\bra}[1]{\langle #1\vert}
\newcommand{\proj}[1]{\ket{#1}\!\bra{#1}}
 
\begin{document}
 
\title{Genuinely nonlocal no-signaling measurements: quantum theory and beyond
}
 
\author{Hari Krishnan SV}
\affiliation{Física Teòrica: Informació i Fenòmens Quàntics, Departament de Física, Universitat Autònoma de Barcelona, 08193 Bellaterra, Spain}
 
\author{Anna Sanpera}
\affiliation{Física Teòrica: Informació i Fenòmens Quàntics, Departament de Física, Universitat Autònoma de Barcelona, 08193 Bellaterra, Spain}
\affiliation{ICREA, Pg.~Llu\'{i}s Companys 23, 08010 Barcelona, Spain}
 
\author{Some Sankar Bhattacharya}
\email{somesankar.bhattacharya@uab.cat}
\affiliation{Física Teòrica: Informació i Fenòmens Quàntics, Departament de Física, Universitat Autònoma de Barcelona, 08193 Bellaterra, Spain}

 
\begin{abstract}
Joint measurements on spatially separated quantum systems lie at the heart of quantum networks, yet which of them can be implemented by distant parties who cannot communicate is only partially understood. We study this question for quantum-to-classical (Q--C) no-signaling boxes, i.e., bipartite measurements whose local marginals do not depend on the input of the distant party. We first show that, under local operations and shared entanglement (LOSE), a Bell projector can appear in a single pair of local outcomes with weight at most $\frac14$, whatever the finite dimension of the shared state, and that this bound is tight. A no-signaling measurement beyond the reach of LOSE can nevertheless be simulated exactly once local Bell-basis measurements are assisted by a Popescu--Rohrlich (PR)-type box. For classical inputs and binary outputs, PR boxes are known to simulate every no-signaling box. Here we show that this picture does not carry over to quantum inputs. Using a semi-quantum witness evaluated on Pauli eigenstates, together with a Tsirelson-type bound for the CHSH game with aborts, we prove that a family of valid no-signaling two-qubit measurements is genuinely nonlocal, i.e., it cannot be realized by shared entanglement of any finite dimension followed by any classical no-signaling box acting on the local outcomes, and hence by any number of PR boxes. In fact, beyond-quantum states in Buscemi's semi-quantum framework provide further genuinely nonlocal boxes that are not even positive. Together, these results establish a strict hierarchy of localizability for two-qubit Q--C boxes with binary outputs, and they show that nonlocal measurements constitute a resource distinct from nonlocal correlations.
\end{abstract}
 
\maketitle
 
\section{Introduction}
Nonlocality is arguably the most striking departure of quantum theory from the classical description of nature. In his seminal work, John Bell showed that the correlations obtained by measuring entangled particles cannot be explained by any local hidden-variable model~\cite{bell1964}
As later observed by Popescu and Rohrlich, however, the no-signaling principle alone permits correlations even stronger than the quantum ones, the paradigmatic example being the PR box~\cite{popescu1994}. A fruitful line of research has since treated nonlocal correlations as an information-theoretic resource~\cite{barrett2005}. In particular, Barrett and Pironio, and independently Jones and Masanes, showed that for binary outputs every bipartite no-signaling box can be simulated with PR boxes, so that the PR box acts as a universal unit of nonlocality~\cite{barrettpironio2005,jones2005}.

Nonlocality, however, is not a property of correlations alone. A joint measurement on a composite system can itself be nonlocal, in the sense that distant parties cannot implement it by acting on their own subsystems. The question of which operations admit such an implementation was formalized by Beckman \emph{et al.} under the name \emph{localizability}~\cite{beckman2001}, and it bears directly on quantum networks and distributed quantum computing. In a pioneering work, Vaidman showed that, with enough shared entanglement, every nonlocal variable can be measured instantaneously, provided the local records are combined afterwards~\cite{vaidman2003}. Clark \emph{et al.} studied the entanglement consumed by such protocols~\cite{clark2010}, and more recently Pauwels \emph{et al.} classified two-qubit joint measurements by the entanglement cost of their localization~\cite{pauwels2025}. In all these works, the final outcome is computed by a referee who sees the records of both parties.

In many situations of interest, however, no such referee is available: each party must produce its own output, and the joint statistics must emerge from the local outputs alone. The natural objects in this setting are quantum-to-classical (Q--C) no-signaling boxes, i.e., bipartite processes that accept a quantum state from each party, return a classical output to each, and have local marginals that do not depend on the input of the distant party. Such boxes connect naturally to Buscemi's semi-quantum framework, in which nonlocality is certified with trusted quantum inputs rather than classical measurement settings~\cite{buscemi2012}. When communication is forbidden, the parties may still share entanglement, and implement measurements by local operations and shared entanglement (LOSE). LOSE alone, however, is severely limited; for instance, it cannot reproduce coherent global projections such as a Bell projection.

Here we ask the question how far classical no-signaling correlations can lift this limitation. More particularly, we ask whether every no-signaling Q--C box can be implemented by local measurements on the inputs and on a shared entangled state, followed by a classical no-signaling box acting on the local outcomes. Since PR boxes suffice for every no-signaling box with classical inputs and binary outputs, one might expect an affirmative answer.

Quite surprisingly, we find that the answer is negative, even within the set of valid quantum measurements. We first show that LOSE can produce a Bell projector in a single pair of local outcomes with weight at most $\frac14$, for shared states of any finite dimension, and that a family of no-signaling measurements excluded from LOSE by Tsirelson's bound is simulated exactly by local Bell measurements assisted by a PR-type box; two PR boxes suffice. We then show that a simple Latin-square construction provides an exact bridge between our setting and the referee-based localizability of Pauwels \emph{et al.}, and we use it to classify the Latin-square Bell measurements: up to relabelings, one is LOSE and the other requires a single PR box. Importantly, we then construct a semi-quantum witness, evaluated on product inputs drawn from the six Pauli eigenstates, which every box built from entanglement and classical no-signaling post-processing obeys, and we show that a one-parameter family of positive no-signaling two-qubit POVMs, which we call biased singlet detectors, violates it. In fact, these measurements cannot be implemented by shared entanglement of any finite dimension followed by any classical no-signaling box, and in particular by any number of PR boxes. We call such boxes \emph{genuine}, or genuinely nonlocal: their nonlocality cannot be traced back to the entanglement and the classical no-signaling correlations that the parties share. Furthermore, beyond-quantum states provide genuine boxes that are not even positive.

Our work thus shows that the PR box, a universal unit of nonlocality for classical inputs and binary outputs, ceases to be universal once the inputs are quantum, and that nonlocal measurements constitute a resource in their own right.

In the following we start with a brief discussion of no-signaling Q--C boxes, semi-quantum scenarios and LOSE protocols (Sec.~\ref{sec:prelim}). Our main results are presented in Sec.~\ref{sec:results}. In Sec.~\ref{sec:robustness} we quantify how far the genuine boxes lie from the free set, in Sec.~\ref{sec:discussion} we summarize the resulting hierarchy and discuss the scope of our results, and in Sec.~\ref{sec:conclusion} we conclude with open problems.

\section{Preliminaries}\label{sec:prelim}
 
\subsection{Quantum-to-Classical No-signaling Boxes}
Let $\mathcal{H}_A$ and $\mathcal{H}_B$ denote finite-dimensional Hilbert spaces associated with Alice and Bob, respectively. A quantum-to-classical (Q--C) box is a bipartite process that accepts quantum states $\rho_A \in \mathcal{D}(\mathcal{H}_A)$ and $\sigma_B \in \mathcal{D}(\mathcal{H}_B)$ as inputs and returns classical outputs $a \in \mathcal{A}$ and $b \in \mathcal{B}$. Mathematically, such a process is described by a family of Hermitian operators $\{E_{ab}\}_{a\in\mathcal{A}, b\in\mathcal{B}}$ acting on $\mathcal{H}_A \otimes \mathcal{H}_B$, satisfying the normalization condition:
\begin{equation}
\sum_{a\in\mathcal{A}, b\in\mathcal{B}} E_{ab} = \mathbb{I}_{AB}.
\end{equation}
Quantum measurements correspond to the special case in which all $E_{ab}\ge0$, so that $\{E_{ab}\}$ is a joint positive operator-valued measure (POVM). A general Q--C box need only assign non-negative probabilities to the allowed inputs, which, as in a semi-quantum scenario, may be restricted to product states. For given inputs $\rho_A$ and $\sigma_B$, the output distribution is given by Born's rule:
\begin{equation}
P(a,b \mid \rho_A, \sigma_B) = \operatorname{Tr}\left[ E_{ab} (\rho_A \otimes \sigma_B) \right].
\end{equation}
 
A Q--C box is called \emph{no-signaling} (NS) if the marginal distribution of each party's output is independent of the input supplied by the other party:
\begin{align}
\sum_{b \in \mathcal{B}} P(a,b \mid \rho_A, \sigma_B) &= P(a \mid \rho_A) \quad \forall \sigma_B, \\
\sum_{a \in \mathcal{A}} P(a,b \mid \rho_A, \sigma_B) &= P(b \mid \sigma_B) \quad \forall \rho_A.
\end{align}
At the operator level, this holds if and only if summing over the outputs of one party removes the dependence on that party's input:
\begin{align}
\sum_{b \in \mathcal{B}} E_{ab} &= E_a^A \otimes \mathbb{I}_B \quad \forall a \in \mathcal{A}, \\
\sum_{a \in \mathcal{A}} E_{ab} &= \mathbb{I}_A \otimes E_b^B \quad \forall b \in \mathcal{B},
\end{align}
where $\{E_a^A\}$ and $\{E_b^B\}$ are valid local Hermitian operators (or valid local POVMs in the purely quantum case) on $\mathcal{H}_A$ and $\mathcal{H}_B$, respectively.
 
In the semi-quantum scenario introduced by Buscemi~\cite{buscemi2012}, the inputs are drawn from fixed finite sets of states $\{\omega_A^s\}_{s\in\mathcal{S}}$ and $\{\omega_B^t\}_{t\in\mathcal{T}}$. The observed behavior is then described by the conditional distributions $P(a,b|s,t) = \operatorname{Tr}[E_{ab} (\omega_A^s \otimes \omega_B^t)]$, and the performance of a box is evaluated through payoff functionals $I_{\mathrm{sq}} = \sum_{a,b,s,t} \beta_{ab,st} P(a,b \mid \omega_A^s, \omega_B^t)$.
 
\subsection{Correlation-assisted Localizability}
 
Recall that a global POVM $\{E_{ab}\}$ is said to be \emph{localizable under local operations and shared entanglement} (LOSE) if Alice and Bob, sharing an entangled state $|\psi\rangle_{A_2 B_2} \in \mathcal{H}_{A_2} \otimes \mathcal{H}_{B_2}$, can implement it without communicating. This requires local POVMs $\{E_a^{A_1 A_2}\}$ on $\mathcal{H}_{A_1} \otimes \mathcal{H}_{A_2}$ and $\{F_b^{B_1 B_2}\}$ on $\mathcal{H}_{B_1} \otimes \mathcal{H}_{B_2}$ such that:
\begin{equation}
E_{ab}^{A_1 B_1} = \operatorname{Tr}_{A_2 B_2} \left[ \left( E_a^{A_1 A_2} \otimes F_b^{B_1 B_2} \right) \left( \mathbb{I}_{A_1 B_1} \otimes |\psi\rangle\langle\psi|_{A_2 B_2} \right) \right].
\end{equation}
 
More generally, the shared resource may be any (possibly mixed) state $\omega$ on $\mathcal{H}_{A_2}\otimes\mathcal{H}_{B_2}$, and the local POVMs $\{E_u\}_{u\in\mathcal{U}}$ on $A_1A_2$ and $\{F_v\}_{v\in\mathcal{V}}$ on $B_2B_1$ may have arbitrary finite outcome sets. The effective measurement on the input systems is
\begin{equation}\label{eq:LOSE-general}
G_{uv} = \Tr_{A_2B_2}\!\left[(E_u\ox F_v)(\mathbb{I}_{A_1}\ox\omega\ox\mathbb{I}_{B_1})\right].
\end{equation}
We write $\omega_{A_2}=\Tr_{B_2}\omega$ and $\omega_{B_2}=\Tr_{A_2}\omega$. The following properties follow directly from Eq.~\eqref{eq:LOSE-general}:
\begin{enumerate}
\item[(G1)] $G_{uv}\ge 0$, since $\bra{\phi}G_{uv}\ket{\phi}=\Tr[(E_u\ox F_v)(\proj{\phi}\ox\omega)]\ge0$, and $\sum_{uv}G_{uv}=\mathbb{I}$.
\item[(G2)] $\sum_v G_{uv}=g^A_u\ox\mathbb{I}$ with $g^A_u=\Tr_{A_2}[E_u(\mathbb{I}\ox\omega_{A_2})]\ge 0$, and likewise $\sum_u G_{uv}=\mathbb{I}\ox g^B_v$ with $g^B_v\ge 0$.
\item[(G3)] Coarse-graining outcomes, $\tilde G_{\alpha\beta}=\sum_{u\in\mathcal{U}_\alpha,\,v\in\mathcal{V}_\beta}G_{uv}$, yields again a LOSE measurement, with the same $\omega$ and the coarse-grained POVMs $\sum_{u\in\mathcal{U}_\alpha}E_u$ and $\sum_{v\in\mathcal{V}_\beta}F_v$.
\end{enumerate}
 
When the local operations are further assisted by classical-to-classical (C--C) no-signaling boxes, we consider the following \emph{correlation-assisted} protocol, which we denote by $Q\text{--}C \circ C\text{--}C$:
\begin{enumerate}
    \item Alice and Bob perform local measurements on their input systems $\mathcal{H}_{A_1}, \mathcal{H}_{B_1}$ (and ancillary entangled systems $\mathcal{H}_{A_2}, \mathcal{H}_{B_2}$), obtaining intermediate classical outcomes $u \in \mathcal{U}$ and $v \in \mathcal{V}$.
    \item The classical variables $(u,v)$ act as inputs to a bipartite classical-to-classical (C--C) no-signaling box characterized by $K(a,b \mid u,v)\equiv P_{\mathrm{NS}}(a,b \mid u,v)$.
    \item The classical outputs $(a,b)$ generated by the C--C box constitute the final outcomes of the Q--C box.
\end{enumerate}
For binary outputs, we denote by $\cF$ the set of all Q--C boxes obtained in this way,
\begin{equation}\label{eq:setF}
M_{ab}=\sum_{u,v}K(a,b\mid u,v)\,G_{uv},\qquad a,b\in\{0,1\},
\end{equation}
with $G$ a finite-dimensional LOSE measurement and $K$ any no-signaling box with binary outputs. Since $K\ge0$ and $G_{uv}\ge0$, every element of $\cF$ is a valid POVM:
\begin{equation}\label{eq:NG-positive}
M_{ab}\ge 0\qquad\text{for all } M\in\cF.
\end{equation}
Moreover, any wiring of finitely many PR boxes acting on the local outcomes produces a no-signaling box from $(u,v)$ to $(a,b)$, so such protocols are contained in $\cF$. Equation~\eqref{eq:setF} with outputs in arbitrary finite sets $\mathcal{A}$ and $\mathcal{B}$ defines the analogous set for more outputs; we need it only in Sec.~\ref{sec:referee-bridge}.
 
We use the following characterization of the extremal C--C boxes with binary outputs.
 
\begin{lemma}[Vertex structure~\cite{jones2005,barrettpironio2005}]\label{lem:vertices}
For any finite input sets and binary outputs, every vertex $K$ of the bipartite no-signaling polytope has, for each input, a marginal that is either deterministic or uniformly random: $K(a|u),K(b|v)\in\{0,\tfrac12,1\}$. Whenever both inputs have uniform marginals, the outputs are perfectly correlated or perfectly anti-correlated. For two inputs per party this reduces to the classification into local deterministic boxes and PR boxes~\cite{barrett2005}.
\end{lemma}
 
\begin{figure*} 
     \centering
     \includegraphics[width=0.80\linewidth]{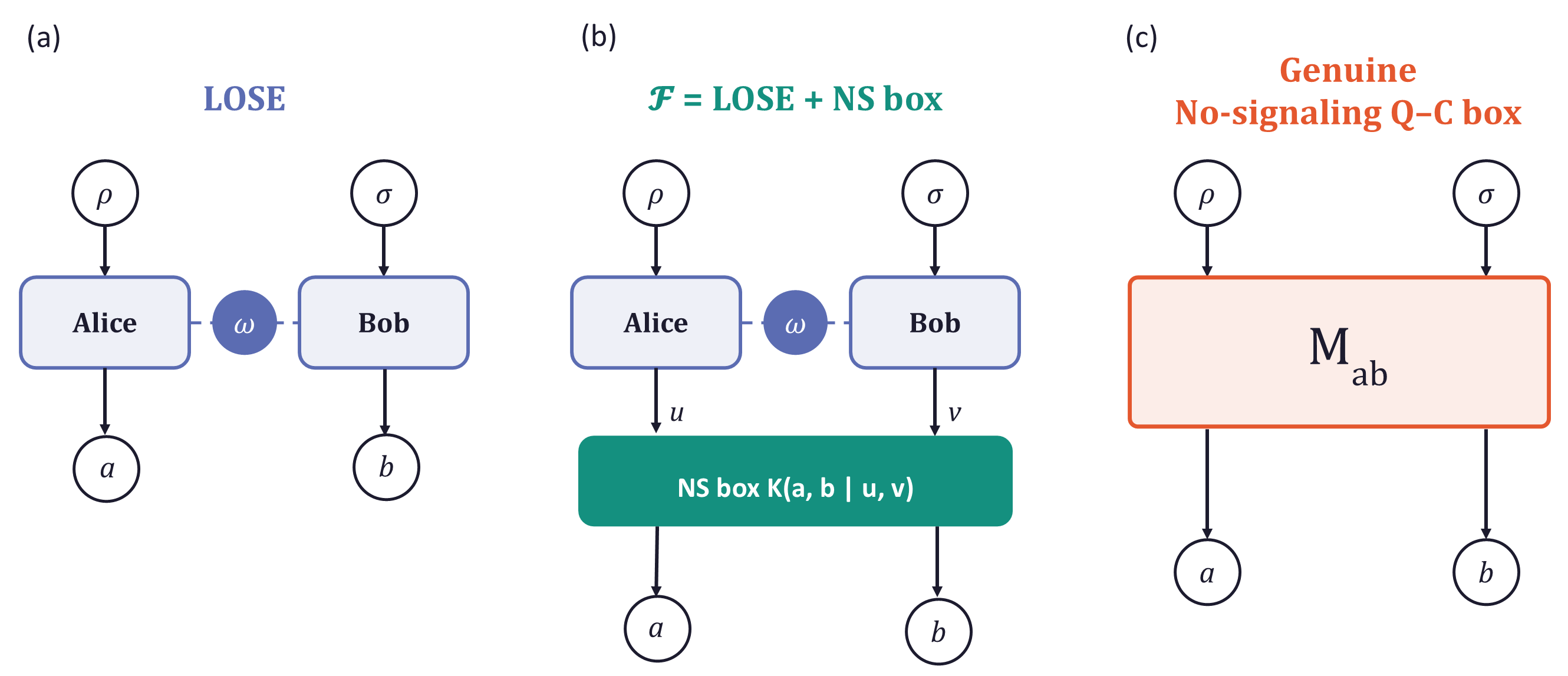}
     \caption{Three classes of quantum-to-classical no-signaling boxes.
  (a)~LOSE: each party measures its input together with its share of a
  shared state $\omega$, and the outcomes are the outputs $a$ and $b$.
  (b)~The free set $\cF$: the local outcomes $u$ and $v$ of a LOSE
  measurement are fed into a classical no-signaling box $K(a,b|u,v)$, which produces the outputs $a$ and $b$.
  (c)~A genuine no-signaling Q--C box $\{M_{ab}\}$ which cannot be
  decomposed as in (b). Our results show that both inclusions,
  $\mathrm{LOSE}\subsetneq\cF\subsetneq\{\text{no-signaling Q--C boxes}\}$,
  are strict.}\label{fig:boxoutline}
 \end{figure*}

\begin{definition}[Genuine vs non-genuine Q--C boxes]
A Q--C box $\{E_{ab}\}$ is termed \emph{non-genuine} if its action can be factorized into a concatenation of local Q--C operations (assisted by shared entanglement) with a classical bipartite no-signaling (C--C) box $P_{\mathrm{NS}}(a,b|u,v)$. Conversely, if a Q--C box cannot be reproduced by any such concatenation---even when $P_{\mathrm{NS}}$ is allowed to be an extreme non-local vertex of the classical no-signaling polytope (e.g., a PR box)---it is called a \emph{genuine} Q--C box. For binary outputs, the non-genuine boxes are exactly the elements of $\cF$.
\end{definition}
Fig.~\ref{fig:boxoutline} depicts the three classes of Q--C boxes that we compare:
(a)~LOSE measurements, in which each party's output is the outcome of a
local measurement on its input and its share of an entangled state;
(b)~the free set $\cF$, in which these local outcomes are further processed by
a classical no-signaling box; and (c)~a genuine no-signaling Q--C box, which cannot be decomposed as in (b).

\section{Results}\label{sec:results}
\subsection{Localizability of NS quantum measurements}\label{sec:referee-bridge}

Before turning to correlation assistance, it is natural to ask which no-signaling quantum measurements distant parties can implement at all, and how our setting relates to the notions of localizability studied earlier. Recall that in the works of Vaidman, of Clark \emph{et al.} and of Pauwels \emph{et al.}~\cite{vaidman2003,clark2010,pauwels2025}, the final outcome is computed by a referee who sees the records of both parties, whereas in our setting each party must produce its own output. In this subsection we make the relation between the two settings precise. We first show that every measurement can be turned into a no-signaling Q--C box by distributing its outcome over two local outputs according to a Latin square (Proposition~\ref{prop:latin}). We then show that such a Latin-square box is non-genuine with a given shared state if and only if the original measurement is localizable with a referee using the same state (Proposition~\ref{prop:referee}), so that the entanglement-cost classification of Pauwels \emph{et al.} transfers directly to our setting. Importantly, this correspondence is limited to boxes with maximally mixed marginals; as we discuss in Remark~\ref{rem:referee}, boxes whose marginals depend on the local inputs behave quite differently, a point that becomes central in Sec.~\ref{sec:positive}. Finally, we return to LOSE without any post-processing and show, using Tsirelson's bound, that a simple family of no-signaling measurements in which a Bell projector appears with sufficiently large weight cannot be implemented by LOSE (Theorem~\ref{thm:alpha}).

\begin{proposition}\label{prop:latin}
Given an $m$-outcome measurement $\{M_i\}_{i=1}^m$, we can construct a no-signaling measurement $\{M_{ab}\}_{a,b=1}^m$ with $m^2$ outcomes by defining $M_{ab} = \frac{1}{m}M_{f(a,b)}$. Here, $f$ is a Latin square of order $m$, i.e., an $m \times m$ array in which each outcome $i$ appears exactly once in every row and every column.
\end{proposition}
 
Since each outcome appears exactly once in every row and every column of $f$, each row and each column of $\{M_{ab}\}$ sums to $\frac1m\mathbb{I}$. The box is therefore no-signaling by construction, with maximally mixed marginals.

Proposition~\ref{prop:latin} turns an arbitrary measurement into a no-signaling Q--C box by distributing its outcome over two local outputs. Interestingly, this simple construction connects our setting to a different notion of localizability, studied systematically by Pauwels \emph{et al.}~\cite{pauwels2025} and going back to the pioneering works of Vaidman and of Clark \emph{et al.}~\cite{vaidman2003,clark2010}. In their setting, a referee prepares a state $\psi_{AB}$ and hands $A$ to Alice and $B$ to Bob, who share entanglement but cannot communicate. Each party measures its share of $\psi$ together with its share of the entangled state and reports the classical outcome to the referee, who must reproduce the Born statistics of a target POVM $\{M_c\}$ for every input state. We say that $\{M_c\}$ is \emph{localizable with a referee} using a shared state $\omega$ if
\begin{equation}\label{eq:referee}
M_c=\sum_{u,v}p(c\mid u,v)\,G_{uv},
\end{equation}
where $G$ is a LOSE measurement of the form~\eqref{eq:LOSE-general} with shared state $\omega$, and $p(c|u,v)$ is an arbitrary classical post-processing performed by the referee, who sees both records. Pauwels \emph{et al.} call a measurement $n$-ebit localizable if Eq.~\eqref{eq:referee} holds with $\omega=\Phi^{+\,\ox n}$. Vaidman showed that every joint measurement can be localized in this sense when unbounded entanglement is available, in the sense that the failure probability of his protocol vanishes as the amount of shared entanglement grows~\cite{vaidman2003,clark2010}; the relevant quantity is therefore the entanglement cost. Pauwels \emph{et al.} introduce finite-resource versions of Vaidman's teleportation-based protocol, in which the parties teleport the system back and forth without communicating their Pauli corrections and stop after a fixed number of rounds. The measurements that can be localized at each level of this scheme form a hierarchy that is closely related to the Clifford hierarchy~\cite{gottesman1999}, and the authors argue that the level of a measurement reflects the complexity of implementing it. Up to local unitaries, exchange of the parties and relabeling of outcomes, they show that exactly three classes of nondegenerate projective two-qubit measurements can be localized with one ebit in this scheme: product measurements, the Bell state measurement, and the $\pi/2$-twisted (BB84) basis. With three ebits there are exactly eight classes, the new ones being the partial Bell state measurement, the elegant joint measurement~\cite{gisin2019}, a twisted Bell state measurement, and two further isoentangled bases. A semidefinite relaxation of Eq.~\eqref{eq:referee}, based on positivity under partial transposition, shows that the elegant joint measurement and one of these isoentangled bases cannot be localized with fewer than three ebits by any protocol. The authors further report numerical evidence for 35 classes at the next level of the scheme, which uses nine ebits, and discuss extensions to higher dimensions and to more parties.
 
The two models differ in where the final outcome is produced. With a referee, the outcome $c$ is computed from both records at once, and the post-processing $p(c|u,v)$ is unrestricted. In our model, each party must produce its output locally, and the only joint post-processing available is a no-signaling box $K(a,b|u,v)$. Setting $c=(a,b)$ and $p=K$ shows that every non-genuine box is localizable with a referee, using the same shared state. The converse does not hold, because the referee may use signaling post-processing, and a measurement localized in this way need not even be a no-signaling Q--C box. The Bell state measurement is a case in point. It is localizable with one ebit: Bob teleports his qubit to Alice, Alice measures in the Bell basis, and the referee corrects her result using Bob's teleportation outcome. However, for any assignment of the two Bell-label bits to the local outputs $a$ and $b$, a marginal $\sum_bM_{ab}$ is a sum of two Bell projectors, such as $\Phi^++\Phi^-=\proj{00}+\proj{11}$, which is not of the form $E^A_a\ox\mathbb{I}$. In the same way, the relabelings of outcomes that Pauwels \emph{et al.} treat as free in their equivalence classes are free only if they can be computed locally; a relabeling that depends on both parties' records must, in our setting, be implemented by a no-signaling box.
 
Proposition~\ref{prop:latin} in fact provides an exact bridge between the two models. Let $f$ be a Latin square of order $m$ and $p(c|u,v)$ a referee's post-processing, and define
\begin{equation}\label{eq:K-latin}
K_f(a,b\mid u,v):=\frac1m\sum_{c}p(c\mid u,v)\,\delta_{f(a,b),c}.
\end{equation}
Since each value $c$ appears exactly once in every row and every column of $f$, both marginals of $K_f$ are uniform for all inputs, so $K_f$ is a no-signaling box. Inserting it into Eq.~\eqref{eq:setF}, now with outputs $a,b\in\{1,\dots,m\}$ and with the LOSE measurement $G$ of Eq.~\eqref{eq:referee}, gives $M_{ab}=\frac1mM_{f(a,b)}$, the box of Proposition~\ref{prop:latin}. Conversely, if this box is non-genuine, $M_{ab}=\sum_{u,v}K(a,b|u,v)G_{uv}$, then $M_c=\sum_{f(a,b)=c}M_{ab}$ is localizable with a referee who outputs $c=f(a,b)$, that is, with $p(c|u,v)=\sum_{f(a,b)=c}K(a,b|u,v)$. We have therefore shown the following.
 
\begin{proposition}\label{prop:referee}
Let $\{M_c\}_{c=1}^m$ be a measurement and $f$ a Latin square of order $m$. Then $\{M_c\}$ is localizable with a referee using a shared state $\omega$ if and only if the no-signaling Q--C box $\{\frac1mM_{f(a,b)}\}$ is non-genuine with the same shared state $\omega$.
\end{proposition}

Proposition~\ref{prop:referee} has three consequences for our analysis. First, the entanglement-cost classification of Pauwels \emph{et al.} transfers directly to Latin-square boxes. For instance, the Latin-square box of the elegant joint measurement is non-genuine with three ebits, but not with one or two. The box of Theorem~\ref{thm:PR-sim} below, at $\alpha=\frac12$, is the case $m=2$, $f(a,b)=a\oplus b$, of the two-outcome measurement $\{\Phi^+,\mathbb{I}-\Phi^+\}$, a coarse-graining of the Bell state measurement; it is non-genuine with one ebit, and Remark~\ref{rem:twoPR} shows how to implement the corresponding box $K_f$ with two PR boxes. Second, Theorem~\ref{thm:LOSE} below shows that the joint post-processing in these protocols cannot be dispensed with. In the one-ebit localization of the Bell state measurement, the element $\Phi^+$ is assembled from four pairs of local outcomes, each contributing $\frac14\Phi^+$ [Eq.~\eqref{eq:Prs}]. Theorem~\ref{thm:LOSE} shows that no single pair of local outcomes can carry more than this weight, whatever the dimension of the shared state, so reaching the full projector requires combining outcomes across the two laboratories, either by a referee or by a no-signaling box. Third, Latin-square boxes have maximally mixed marginals, $\sum_bM_{ab}=\frac1m\mathbb{I}$, so their local outputs carry no information about the local inputs. For such boxes, Proposition~\ref{prop:referee} reduces genuineness to entanglement cost. In particular, since every measurement can be localized with a referee, at least approximately, when unbounded entanglement is available, every Latin-square box can be approximated arbitrarily well by LOSE followed by a no-signaling box.

\begin{remark}[Localizability with a referee does not imply non-genuineness]\label{rem:referee}
Proposition~\ref{prop:referee} should not be read as the statement that every no-signaling box that is localizable with a referee is non-genuine. It concerns only boxes of the Latin-square form $\{\frac1mM_{f(a,b)}\}$, all of which have maximally mixed marginals. For a general no-signaling box $\{M_{ab}\}$, localizability with a referee who outputs $c=(a,b)$ is necessary for non-genuineness, but not sufficient, since the referee may use signaling post-processing. The biased singlet detector $M(t)$ of Sec.~\ref{sec:positive} illustrates this. At $t=0$, $M(0)$ is the Latin-square box of the two-outcome measurement $\{\mathbb{I}-\Psi^-,\Psi^-\}$ and is non-genuine with one ebit. For $t>0$, however, its marginals $\frac12(\mathbb{I}\pm tZ)$ are no longer maximally mixed, so $M(t)$ is not the Latin-square box of any measurement, and Proposition~\ref{prop:referee} does not apply. Being a POVM, $M(t)$ can be localized with a referee, at least approximately, once enough entanglement is available, and yet for $0<t<2-\sqrt2$ Theorem~\ref{thm:main} excludes it from $\cF$. Importantly, Theorem~\ref{thm:main} is a linear inequality that holds for shared states of every finite dimension, and hence also on the closure of $\cF$; $M(t)$ therefore stays outside $\cF$ however much entanglement is shared. In other words, for Latin-square boxes genuineness is a question of entanglement cost, whereas for boxes with biased marginals it is an obstruction that no amount of entanglement removes.
\end{remark}

We now return to LOSE without any post-processing. We first show that Tsirelson's bound excludes from LOSE a simple family of no-signaling measurements in which a Bell projector appears with sufficiently large weight.

\begin{theorem}\label{thm:alpha}

For $0\le\alpha\le\tfrac12$ let
\[
  E^{(\alpha)}_{00}=E^{(\alpha)}_{11}=\alpha\,\Phi^+,\qquad
  E^{(\alpha)}_{01}=E^{(\alpha)}_{10}=\tfrac12\big(\id-2\alpha\,\Phi^+\big).
\]
Then:
\begin{enumerate}
  \item[(i)] $E^{(\alpha)}$ is a no-signaling two-qubit measurement;
  \item[(ii)]
        $E^{(\alpha)}$ is not LOSE for $\alpha>\frac{\sqrt2-1}{2}$.
\end{enumerate}
\end{theorem}
\begin{proof}
(i) Since $0\le\Phi^+\le\id$ and $0\le\alpha\le\tfrac12$, all four effects
are positive semidefinite: $E^{(\alpha)}_{00}=E^{(\alpha)}_{11}=\alpha\Phi^+\ge0$ and
\begin{align}
  E^{(\alpha)}_{01}=E^{(\alpha)}_{10}
  &=\tfrac12(\id-\Phi^+)
  +\tfrac12(1-2\alpha)\Phi^+\ge0 .\nonumber
\end{align}
Moreover
\begin{equation*}
  \sum_{a,b}E^{(\alpha)}_{ab}=2\alpha\Phi^++(\id-2\alpha\Phi^+)=\id ,
\end{equation*}
so $E^{(\alpha)}$ is a measurement. For each $a\in\{0,1\}$,
\begin{align*}
  E^{(\alpha)}_{a0}+E^{(\alpha)}_{a1}
  &=\alpha\Phi^++\tfrac12\id-\alpha\Phi^+\\
  &=\tfrac12\,\id_{A_0}\otimes\id_{B_0},
\end{align*}
and likewise $E^{(\alpha)}_{0b}+E^{(\alpha)}_{1b}=\tfrac12\,\id_{A_0}\otimes\id_{B_0}$
for each $b\in\{0,1\}$. Hence Alice's marginal effects have the form
$A_a\otimes\id_{B_0}$ and Bob's the form $\id_{A_0}\otimes B_b$, i.e.\
$E^{(\alpha)}$ is no-signaling.

\medskip

(ii) Suppose, for contradiction, that $E^{(\alpha)}$ is LOSE for $\alpha>\frac{\sqrt2-1}{2}$ . Then there exist
finite-dimensional systems $A',B'$, a state $\omega_{A'B'}$, a POVM
$\{M^A_a\}_{a\in\{0,1\}}$ on $A_0A'$ for Alice and a POVM
$\{M^B_b\}_{b\in\{0,1\}}$ on $B'B_0$ for Bob such that, for every state
$\rho_{A_0B_0}$ and all $a,b\in\{0,1\}$,
\begin{align}
  &\Tr\!\big[E^{(\alpha)}_{ab}\,\rho_{A_0B_0}\big]\nonumber\\
  &\quad=\Tr\!\Big[\big(M^A_a\otimes M^B_b\big)
          \big(\rho_{A_0B_0}\otimes\omega_{A'B'}\big)\Big],
  \label{eq:LOSE-E}
\end{align}
where on the right-hand side the systems are ordered as $A_0A'B'B_0$. By a
Naimark dilation with local ancillas (absorbed into $\omega$) we may assume
that all $M^A_a$ and $M^B_b$ are projectors, and by purification that
$\omega=\proj{\omega}$ is pure. When $\rho_{A_0B_0}$ ranges over the Bell states, this setup can be viewed as a strategy for the CHSH game, as we now explain.

A referee draws $x,y\in\{0,1\}$ uniformly at random and sends $x$ to Alice
and $y$ to Bob; they output bits $a,b'$ with $b'=b\oplus1$, and win if and only if
\begin{equation*}
  a\oplus b'=x\cdot y .
\end{equation*}

Alice and Bob share $\ket{\Psi^-}_{A_0B_0}\otimes\ket{\omega}_{A'B'}$, with
$\ket{\Psi^-}=(\ket{01}-\ket{10})/\sqrt2$, Alice holding $A_0A'$ and Bob
holding $B'B_0$. On input $x$, Alice applies $Z^x$ to $A_0$, measures
$\{M^A_a\}$ on $A_0A'$ and outputs $a$. On input $y$, Bob applies $X^y$ to
$B_0$, measures $\{M^B_b\}$ on $B'B_0$ and outputs $b'=b\oplus1$. Writing
\begin{equation*}
  \Phi_{xy}=(Z^x\otimes X^y)\,\Psi^-\,(Z^x\otimes X^y)^\dagger ,
\end{equation*}
a direct computation gives $\Phi_{00}=\Psi^-$, $\Phi_{10}=\Psi^+$,
$\Phi_{01}=\Phi^-$ and $\Phi_{11}=\Phi^+$; in particular
$\Tr[\Phi^+\Phi_{xy}]=\delta_{x1}\delta_{y1}$. By \eqref{eq:LOSE-E} with
$\rho_{A_0B_0}=\Phi_{xy}$,
\begin{align}
  \Pr[a,b\mid x,y]
  &=\Tr\!\Big[\big(M^A_a\otimes M^B_b\big)
     \big(\Phi_{xy}\otimes\omega_{A'B'}\big)\Big]\nonumber\\
  &=\Tr\!\big[E^{(\alpha)}_{ab}\,\Phi_{xy}\big].
  \label{eq:stats}
\end{align}

By \eqref{eq:stats},
\begin{align*}
  \Pr[a\oplus b=0\mid x,y]
&=\Tr\!\big[(E^{(\alpha)}_{00}+E^{(\alpha)}_{11})\,\Phi_{xy}\big]\\
  &=2\alpha\,\Tr[\Phi^+\Phi_{xy}]\\
  &=2\alpha\,\delta_{x1}\delta_{y1}.
\end{align*}
 This gives $  \Pr[a\oplus b=0\mid 0,0]=  \Pr[a\oplus b=0\mid 0,1]=  \Pr[a\oplus b=0\mid 1,0]=0$. 
Since $a\oplus b'=a\oplus b\oplus1$, on each of the inputs
$(0,0),(0,1),(1,0)$ we have 
$a\oplus b'=1=x\cdot y$ and the players win with probability $1$. On input
$(1,1)$ they win if and only if $a\oplus b=0$, which happens with probability
$2\alpha$. Hence,
\begin{equation}\label{eq:pwin-E}
p_{\mathrm{win}}=\tfrac14\big(1+1+1+2\alpha\big)=\frac{3+2\alpha}{4}.
\end{equation}

The strategy above is a quantum strategy for the CHSH game: Alice and Bob
share the state $\ket{\Psi^-}_{A_0B_0}\otimes\ket{\omega}_{A'B'}$ and each
performs a local measurement that depends only on their own input.
Tsirelson's bound for the CHSH game is
\begin{equation}\label{eq:tsirelson}
  p_{\mathrm{win}}\le\cos^2\frac{\pi}{8}=\frac{2+\sqrt2}{4}.
\end{equation}

Combining \eqref{eq:pwin-E} and \eqref{eq:tsirelson} gives
$\frac{3+2\alpha}{4}\le\frac{2+\sqrt2}{4}$, i.e.\
$\alpha\le\frac{\sqrt2-1}{2}$. Hence for $\alpha>\frac{\sqrt2-1}{2}$ the
assumption that $E^{(\alpha)}$ is LOSE is false.
\end{proof}


\subsection{Correlation-assisted localizability of NS quantum measurements}\label{sec:corr-assist}

Theorem~\ref{thm:alpha} shows that LOSE alone cannot implement the measurements $E^{(\alpha)}$ once $\alpha>\frac{\sqrt2-1}{2}$. Here we ask whether classical no-signaling correlations, acting on the local outcomes, can lift this restriction. Interestingly, we find that they can, and with modest resources. In Theorem~\ref{thm:PR-sim} we show that, for every $\frac{\sqrt2-1}{2}<\alpha\le\frac12$, the measurement $E^{(\alpha)}$ is reproduced exactly, for every input state, when the parties perform local Bell-basis measurements on their inputs and on a shared maximally entangled pair, and feed the resulting Bell labels into a no-signaling box that checks their equality. This box is nonlocal (Lemma~\ref{lem:box-nonlocal}), but it can be built from two PR boxes (Remark~\ref{rem:twoPR}). The measurements $E^{(\alpha)}$ thus separate LOSE from the free set $\cF$. Finally, we show that LOSE is constrained already by a single measurement element: if one element of a LOSE measurement is proportional to the Bell projector, $M_{00}=\lambda\,\Phi^+$, then $\lambda\le\frac14$, whatever the dimension of the shared state, and this bound is tight (Theorem~\ref{thm:LOSE}). In the protocol of Theorem~\ref{thm:PR-sim}, each pair of equal Bell labels contributes exactly this maximal weight $\frac14\Phi^+$; in other words, it is the combination of several pairs of local outcomes by a no-signaling box that allows correlation assistance to go beyond LOSE.

\begin{theorem}[Simulation of a Bell-projection correlation by local Bell measurements and a PR-type box]\label{thm:PR-sim}
Let $\frac{\sqrt{2}-1}{2}<\alpha\le\tfrac12$. Let Alice and Bob receive a two-qubit
state $\tau_{xy}$ on systems $AB$ and define
\[
  q_{xy}=\Tr\!\left[\Phi^+_{AB}\,\tau_{xy}\right],
\]
where
\[
  \Phi^+_{AB}=|\Phi^+\rangle\!\langle\Phi^+|_{AB},\qquad
  |\Phi^+\rangle=\frac{|00\rangle+|11\rangle}{\sqrt2}.
\]
Consider the binary-outcome joint POVM on $AB$ with outcomes
$(a,b)\in\{0,1\}^2$ given by
\[
  E^{(\alpha)}_{00}=E^{(\alpha)}_{11}=\alpha\,\Phi^+_{AB},
\]
and
\[
  E^{(\alpha)}_{01}=E^{(\alpha)}_{10}=\tfrac12\bigl(I_{AB}-2\alpha\,\Phi^+_{AB}\bigr).
\]
Then the corresponding behaviour is
\[
  P(00|x,y)=P(11|x,y)=\alpha\,q_{xy},
\]
and
\[
  P(01|x,y)=P(10|x,y)=\tfrac12-\alpha\,q_{xy}.
\]
Moreover, this same behaviour can be reproduced, for every input state
$\tau_{xy}$, in a Buscemi-type scenario in which Alice and Bob share
\[
  \omega_{A'B'}=\Phi^+_{A'B'},
\]
perform local Bell-basis measurements on $AA'$ and $BB'$, and then use a
PR-type no-signaling box.
\end{theorem}
\begin{proof}
The behaviour follows directly from
$P(ab|x,y)=\Tr\!\big[E^{(\alpha)}_{ab}\,\tau_{xy}\big]$. For the simulation, label the Bell basis by $c=(c_1,c_0)\in\{0,1\}^2$, with
$\Phi_c=(I\otimes X^{c_1}Z^{c_0})\,\Phi^+\,(I\otimes X^{c_1}Z^{c_0})^\dagger$, so that
$\Phi_{00}=\Phi^+$. Let Alice's Bell measurement on $AA'$ give the two-bit label
$r=(r_1,r_0)\in\{0,1\}^2$ and Bob's on $BB'$ give $s=(s_1,s_0)\in\{0,1\}^2$. By entanglement swapping through $\Phi^+_{A'B'}$, the pair
$(r,s)$ corresponds to the effect $\tfrac14\Phi_{r\oplus s}$ on $AB$. Since this
is an identity between operators, it holds for every input state, entangled or
not:
\begin{equation}\label{eq:Prs}
  P(r,s|x,y)=\tfrac14\Tr\!\big[\Phi_{r\oplus s}\,\tau_{xy}\big].
\end{equation}
In particular, since $r=s$ if and only if $r\oplus s=00$,
\[
  P(r=s\,|\,x,y)=\Tr\!\big[\Phi^+\,\tau_{xy}\big]=q_{xy}.
\]
Alice and Bob input $r$ and $s$ into the box defined, for $r=s$, by
\[
  P(a,b|r,s)=
  \begin{cases}
    \alpha, & a=b,\\
    \tfrac12-\alpha, & a\neq b,
  \end{cases}
\]
and, for $r\neq s$, by
\[
  P(a,b|r,s)=
  \begin{cases}
    0, & a=b,\\
    \tfrac12, & a\neq b.
  \end{cases}
\]
For all $r,s$ its marginals are uniform, $P(a|r,s)=P(b|r,s)=\tfrac12$, so the
box is no-signaling.

\begin{lemma}[The box is nonlocal]\label{lem:box-nonlocal}
Let $\mathcal{R}$ be a finite set and $0<\alpha\le\tfrac12$. For inputs
$r,s\in\mathcal{R}$ and outputs $a,b\in\{0,1\}$, let $P(a,b|r,s)$ be defined, for
$r=s$, by
\[
  P(a,b|r,s)=
  \begin{cases}
    \alpha, & a=b,\\
    \tfrac12-\alpha, & a\neq b,
  \end{cases}
\]
and, for $r\neq s$, by
\[
  P(a,b|r,s)=
  \begin{cases}
    0, & a=b,\\
    \tfrac12, & a\neq b.
  \end{cases}
\]
This box is no-signaling. If $|\mathcal{R}|\ge3$, it is nonlocal, i.e.\ it cannot
be written as a convex combination of deterministic local strategies. If
$|\mathcal{R}|=2$, it is local.
\end{lemma}

\begin{proof}
For all $r,s$ the marginals are uniform, $P(a|r,s)=P(b|r,s)=\tfrac12$, so the
box is no-signaling.

Let $|\mathcal{R}|\ge3$ and suppose the box is local. Then
\[
  P(a,b|r,s)=\sum_\lambda p(\lambda)\,
  [\,a=f_\lambda(r)\,]\,[\,b=g_\lambda(s)\,]
\]
for a probability distribution $p(\lambda)$ and functions
$f_\lambda,g_\lambda:\mathcal{R}\to\{0,1\}$. Fix $\lambda$ with $p(\lambda)>0$ and
write $f=f_\lambda$, $g=g_\lambda$. Since $P(a=b|r,s)=0$ whenever $r\neq s$,
\begin{equation}\label{eq:neq-det}
  f(r)\oplus g(s)=1\qquad\text{for all } r\neq s .
\end{equation}
Let $r,w\in\mathcal{R}$. Since $|\mathcal{R}|\ge3$, we can choose
$t\notin\{r,w\}$, and \eqref{eq:neq-det} applied to $(r,t)$ and $(w,t)$ gives
$f(r)\oplus g(t)=1=f(w)\oplus g(t)$, so $f(r)=f(w)$. Hence $f$ is constant,
$f\equiv f_0$, and by the same argument $g\equiv g_0$, with $f_0\oplus g_0=1$ by
\eqref{eq:neq-det}. Then $f(r)\oplus g(r)=1$ also for $r=s$, so every
deterministic strategy in the decomposition outputs $a\neq b$ when $r=s$. This
contradicts $P(a=b|r,s)=2\alpha>0$ for $r=s$.

Let $\mathcal{R}=\{0,1\}$. With a shared uniform bit $k$ and a shared bit $u$
with $\Pr[u=1]=2\alpha$, the local strategy that outputs $a=k\oplus r$,
$b=k\oplus s$ if $u=1$, and $a=k$, $b=k\oplus1$ if $u=0$, reproduces the box,
since $a\oplus b=r\oplus s$ in the first case.
\end{proof}

Combining,
\begin{align*}
  P(a,a|x,y)&=\alpha\,P(r=s\,|\,x,y)=\alpha\,q_{xy},\\
  P(a,a\oplus1|x,y)&=\tfrac12-\alpha\,P(r=s\,|\,x,y)\\
  &=\tfrac12-\alpha\,q_{xy},
\end{align*}
which is the behaviour of $E^{(\alpha)}$ for every input state $\tau_{xy}$.
\end{proof}

\begin{remark}[Number of PR boxes]\label{rem:twoPR}

Two PR boxes suffice for every $0<\alpha\le\frac12$. Define
$\operatorname{NEQ}(r,s)=0$ if $r=s$ and $1$ otherwise. Since $r=s$ exactly when
$r_1=s_1$ and $r_0=s_0$, expanding
$1\oplus\operatorname{NEQ}(r,s)=(1\oplus r_1\oplus s_1)(1\oplus r_0\oplus s_0)$ over
$\mathbb{F}_2$ gives
\[
  \operatorname{NEQ}(r,s)=\ell_A(r)\oplus\ell_B(s)\oplus r_1s_0\oplus r_0s_1,
\]
with $\ell_A(r)=r_1\oplus r_0\oplus r_1r_0$ and $\ell_B(s)=s_1\oplus s_0\oplus s_1s_0$.
Alice and Bob input $(r_1,s_0)$ into a first PR box and $(r_0,s_1)$ into a second,
obtaining $a_1\oplus b_1=r_1s_0$ and $a_2\oplus b_2=r_0s_1$. Alice sets
$e_A=\ell_A(r)\oplus a_1\oplus a_2$ and Bob sets $e_B=\ell_B(s)\oplus b_1\oplus b_2$,
so that $e_A\oplus e_B=\operatorname{NEQ}(r,s)$. With a shared bit $u$ with
$\Pr[u=1]=2\alpha$, they output $a=k\oplus e_A$ and $b=k\oplus e_B$ if $u=1$, and
$a=k$ and $b=k\oplus1$ if $u=0$. For $r\neq s$ the outputs always differ, and for
$r=s$ they agree exactly when $u=1$, i.e.\ with probability $2\alpha$, split
equally between $a=b=0$ and $a=b=1$.

In particular, in the range $\alpha>\frac{\sqrt2-1}{2}$ of
Theorem~\ref{thm:PR-sim}, exactly two PR boxes are needed.
\end{remark}


Summarizing, the measurements $E^{(\alpha)}$ with $\frac{\sqrt{2}-1}{2}<\alpha\leq \frac{1}{2}$ are not LOSE (Theorem~\ref{thm:alpha}), yet they lie in $\cF$ (Theorem~\ref{thm:PR-sim}). Theorem~\ref{thm:alpha} constrains all four elements of the measurement at once. We now show that a constraint already arises from a single element: if one element of a LOSE measurement is proportional to the Bell projector, $M_{00}=\lambda\,\Phi^+$, then necessarily $\lambda\le\frac14$.
 
\begin{theorem}\label{thm:LOSE}
Let Alice and Bob each possess a 2-dimensional input quantum system (qubits), denoted $\mathcal{H}_{A_1}$ and $\mathcal{H}_{B_1}$. Suppose they share an arbitrary bipartite pure entangled resource state $\vert\psi\rangle$ on $d$-dimensional spaces $\mathcal{H}_{A_2} \otimes \mathcal{H}_{B_2}$ (for any finite $d \ge 2$). Without any classical communication (a LOSE protocol), Alice performs a local POVM element $E$ (corresponding to output $0$) on $\mathcal{H}_{A_1} \otimes \mathcal{H}_{A_2}$, and Bob performs a local POVM element $F$ (corresponding to output $0$) on $\mathcal{H}_{B_1} \otimes \mathcal{H}_{B_2}$. If their effective joint POVM element on the input qubits is proportional to the Bell state projector,
$$M_{00} = \lambda \vert\Phi^+\rangle\langle\Phi^+\vert_{A_1 B_1} \quad \text{where} \quad \vert\Phi^+\rangle = \frac{1}{\sqrt{2}}(\vert 00\rangle + \vert 11\rangle)$$
then the weight $\lambda$ is bounded by
$$\lambda \le \frac{1}{4},$$
and this bound is tight.
\end{theorem}

The proof is presented in Appendix \ref{app:lambda bound}.

\subsection{Latin-square Bell measurements}\label{sec:latin}

Proposition~\ref{prop:latin}, applied to the Bell state measurement, gives no-signaling
Q--C boxes with four outcomes per party. We use the Bell labelling of the proof of Theorem~\ref{thm:PR-sim},
$\Phi_c=(\mathbb{I}\ox\sigma_c)\,\Phi^+\,(\mathbb{I}\ox\sigma_c)^\dagger$ with
$\sigma_c=X^{c_1}Z^{c_0}$ and $c=(c_1,c_0)\in\{0,1\}^2$, so that
$\Phi_{00}=\Phi^+$, $\Phi_{01}=\Phi^-$, $\Phi_{10}=\Psi^+$ and
$\Phi_{11}=\Psi^-$. We identify a label $c$ with the integer
$\bar c=2c_1+c_0\in\mathbb{Z}_4$, write $\mathrm{bin}(k)$ for the label of
$k\in\mathbb{Z}_4$, and label the outcomes of each party by $\mathbb{Z}_4$.

\begin{definition}[Latin-square Bell measurement]\label{def:latin}
Let $f:\mathbb{Z}_4\times\mathbb{Z}_4\to\{0,1\}^2$ be a Latin square, i.e.\
every row $f(i,\cdot)$ and every column $f(\cdot,j)$ is a bijection. The
associated Latin-square Bell measurement has outcomes $(i,j)$, with $i$ output
by Alice and $j$ by Bob, and effects
\[
  M^f_{ij}=\tfrac14\,\Phi_{f(i,j)} .
\]
We call $f$ of XOR type if $f(i,j)=\mathrm{bin}(i)\oplus\mathrm{bin}(j)$, the
Cayley table of $\mathbb{Z}_2\times\mathbb{Z}_2$, and of cyclic type if
$f(i,j)=\mathrm{bin}(i+j\bmod 4)$, the Cayley table of $\mathbb{Z}_4$.
\end{definition}

By Proposition~\ref{prop:latin}, $M^f$ is a no-signaling measurement with
$\sum_jM^f_{ij}=\sum_iM^f_{ij}=\frac14\mathbb{I}$, so both marginals are uniform.
LOSE measurements with four outcomes per party are defined by
Eq.~\eqref{eq:LOSE-general}.

\begin{theorem}[XOR type is LOSE]\label{thm:xor-lose}
The XOR-type Latin-square Bell measurement is LOSE, using one shared copy of
$\Phi^+$.
\end{theorem}

\begin{proof}
Alice and Bob share $\Phi^+_{A_2B_2}$. Alice measures $A_1A_2$ in the Bell
basis and obtains $r$; Bob measures $B_2B_1$ in the Bell basis and obtains $s$.
By Eq.~\eqref{eq:Prs}, the pair $(r,s)$ corresponds to the effect
$\frac14\Phi_{r\oplus s}$ on $A_1B_1$. Alice outputs $i=\bar r$ and Bob outputs
$j=\bar s$, so the effect of outcome $(i,j)$ is
\[
  \tfrac14\,\Phi_{\mathrm{bin}(i)\oplus\mathrm{bin}(j)}=M^f_{ij}
\]
for the XOR-type square $f$, as an identity between operators.
\end{proof}

\begin{theorem}[Cyclic type is not LOSE]\label{thm:cyclic}
Let $M$ be the cyclic-type Latin-square Bell measurement. Then $M$ is not
LOSE.
\end{theorem}

\begin{proof}
Let $G$ be LOSE, given by Eq.~\eqref{eq:LOSE-general} with a state $\omega$ on
$A_2B_2$, a POVM $\{E_i\}$ on $A_1A_2$ and a POVM $\{F_j\}$ on $B_2B_1$.

A referee draws $x,y\in\{0,1\}$ uniformly at random and sends $x$ to Alice and
$y$ to Bob; they output bits $a,b$ and win if and only if
\[
  a\oplus b=x\cdot y .
\]
Alice and Bob share $\Phi^+_{A_1B_1}\ox\omega_{A_2B_2}$. On input $x$, Alice
applies $Z^x$ to $A_1$ and measures $\{E_i\}$ on $A_1A_2$; on input $y$, Bob
applies $Z^y$ to $B_1$ and measures $\{F_j\}$ on $B_2B_1$. Since
$(Z\ox Z)\ket{\Phi^+}=\ket{\Phi^+}$, the state of $A_1B_1$ is
\[
  (Z^x\ox Z^y)\,\Phi^+\,(Z^x\ox Z^y)^\dagger=\Phi_{(0,\,x\oplus y)},
\]
so the outcomes $(i,j)$ occur with probability
$\Tr[G_{ij}\,\Phi_{(0,\,x\oplus y)}]$.

For $G=M$, the outcomes satisfy $(i+j)\bmod 4=x\oplus y$ with certainty.
Hence
\[
  \Pr[i,j\mid x,y]=\tfrac14\Tr\!\big[\Phi_{\mathrm{bin}((i+j)\bmod 4)}\,
  \Phi_{(0,\,x\oplus y)}\big],
\]
which, by orthogonality of the Bell states, vanishes unless
$\mathrm{bin}((i+j)\bmod 4)=(0,x\oplus y)$, i.e.\ unless
$(i+j)\bmod 4=x\oplus y$. Alice and Bob first
remove their own inputs: Alice computes $k=(i-x)\bmod 4$ and Bob computes
$l=(j-y)\bmod 4$. Since $x\oplus y=x+y-2xy$ for bits $x,y$,
\[
  (k+l)\bmod 4=(2\,xy)\bmod 4 ,
\]
Write $k$ and
$l$ in binary, $k=2k_1+k_0$ and $l=2l_1+l_0$ with $k_1,k_0,l_1,l_0\in\{0,1\}$.
Since $k+l$ is even, $k_0=l_0$, and therefore $k+l=2\,(k_1+l_1+k_0)$, which gives
\[
  xy=(k_1+l_1+k_0)\bmod 2=k_1\oplus l_1\oplus k_0 .
\]
Alice knows $k_1$ and $k_0$, and Bob knows $l_1$, so they output
\[
  a=k_1\oplus k_0,\qquad b=l_1,
\]
which gives $a\oplus b=xy$, and the players win. Thus, if $M$ were LOSE,
the strategy above would win with probability $1$. It is a quantum strategy
for the CHSH game, so Tsirelson's bound~\cite{tsirelson1980} gives
$p_{\mathrm{win}}\le\cos^2(\pi/8)<1$. Hence $M$ is not LOSE.

\end{proof}

\begin{theorem}[Cyclic type with one PR box]\label{thm:cyclic-pr}
The cyclic-type Latin-square Bell measurement lies in $\cF$: it can be
implemented with one shared copy of $\Phi^+$, local Bell measurements and a
single PR box.
\end{theorem}

\begin{proof}
As in the proof of Theorem~\ref{thm:xor-lose}, Alice and Bob obtain Bell labels
$r=(r_1,r_0)$ and $s=(s_1,s_0)$, and the pair $(r,s)$ corresponds to the effect
$\frac14\Phi_{r\oplus s}$ on $A_1B_1$. Over the integers mod $4$,
\[
  \bar r+\bar s\equiv\overline{r\oplus s}+2\,r_0s_0\pmod 4 ,
\]
since $2(r_1+s_1)\equiv2(r_1\oplus s_1)$ and $r_0+s_0=(r_0\oplus s_0)+2r_0s_0$.
Alice and Bob input $r_0$ and $s_0$ into a PR box and obtain $a'$, $b'$ with
$a'\oplus b'=r_0s_0$. They output
\[
  i=\bar r+2a',\qquad j=\bar s+2b'\pmod 4 .
\]
Then $i+j\equiv\overline{r\oplus s}+2r_0s_0+2(a'\oplus b')\equiv\overline{r\oplus s}\pmod 4$,
i.e.\ $\mathrm{bin}(i+j)=r\oplus s$. For fixed $(i,j)$, each value of $a'$
determines exactly one pair $(r,s)$, and in both cases
$r\oplus s=\mathrm{bin}(i+j)$. Hence the effect of outcome $(i,j)$ is
\[
  \sum_{a'}\tfrac12\cdot\tfrac14\,\Phi_{\mathrm{bin}(i+j)}=\tfrac14\,\Phi_{\mathrm{bin}(i+j)},
\]
which is the cyclic-type measurement, as an identity between operators.
\end{proof}

\begin{corollary}[Classification]\label{cor:latin-class}
Every Latin square of order four is isotopic, by permutations of rows, columns
and symbols, to exactly one of the two Cayley tables of
Definition~\ref{def:latin}~\cite{DenesKeedwell}. A Latin-square Bell
measurement is LOSE if and only if its Latin square is isotopic to the XOR
type, and every Latin-square Bell measurement lies in $\cF$, using one shared
copy of $\Phi^+$ and at most one PR box.
\end{corollary}

\begin{proof}
Permutations of rows and of columns are local relabelings of Alice's and Bob's
outputs and preserve both LOSE and membership in $\cF$. A permutation of
symbols replaces $f$ by $h\circ f$ for a bijection $h$ of $\{0,1\}^2$. Every
such bijection is affine over $\mathbb{F}_2$, $h(v)=Av\oplus d$ with $A$
invertible, since the affine group of $\mathbb{F}_2^2$ has order $24=4!$. Then
$h^{-1}(r\oplus s)=r'\oplus s'$ with $r'=A^{-1}(r\oplus d)$ and $s'=A^{-1}s$, so
Alice and Bob can replace their Bell labels $r,s$ by $r',s'$ in the
constructions of Theorems~\ref{thm:xor-lose} and~\ref{thm:cyclic-pr}.

Conversely, let $f(i,j)=h(\alpha(i)+\beta(j)\bmod 4)$ be isotopic to the cyclic
type, with permutations $\alpha,\beta$. Let $c_0=h(0)$, $c_1=h(1)$ and
$e=c_0\oplus c_1$. Since $(\sigma_e\ox\mathbb{I})\ket{\Phi_c}$ and
$(\mathbb{I}\ox\sigma_e)\ket{\Phi_c}$ are both proportional to $\ket{\Phi_{c\oplus e}}$,
Alice and Bob can share $\Phi_{c_0}$ on $A_1B_1$ and apply $\sigma_e^x$ and
$\sigma_e^y$, which prepares $\Phi_{h(x\oplus y)}$. The proof of
Theorem~\ref{thm:cyclic} then applies with $k=\alpha(i)-x$ and $l=\beta(j)-y$.
\end{proof}
 
\subsection{Genuine Q--C boxes among quantum measurements}\label{sec:positive}
 
Recall from Eq.~\eqref{eq:NG-positive} that every non-genuine box is a valid POVM. Positivity thus provides a first obstruction, and in Sec.~\ref{sec:BQS} we exploit it to obtain genuine boxes from beyond-quantum states. It is therefore natural to ask whether positivity is the only obstruction, i.e., whether every positive no-signaling measurement with binary outputs is non-genuine. For classical inputs and binary outputs, the analogous statement is true: every no-signaling box is a convex mixture of vertices that PR boxes can simulate~\cite{barrett2005,jones2005,barrettpironio2005}. Quite surprisingly, we find that this fails for quantum inputs.
 
Throughout this section, $A_1$ and $B_1$ are qubits, $\Phi^\pm$ and $\Psi^\pm$ denote the Bell projectors, $\Psi^-=\proj{\psi^-}$, and
\begin{equation}
\Omega_0:=\mathbb{I}-\Psi^-,\quad \Omega_1:=\Psi^-,\quad Z_A:=Z\ox\mathbb{I},\quad Z_B:=\mathbb{I}\ox Z.
\end{equation}
 
\subsubsection{The task.}
A referee tests a measurement device shared by Alice and Bob, each of whom receives one qubit and must return one bit, $a$ and $b$. In every round, the referee plays one of two kinds of round, chosen at random.
\begin{enumerate}
\item[(i)] With probability $q$, he plays a \emph{singlet round}. He prepares one of the four Bell states $\Phi^+,\Phi^-,\Psi^+,\Psi^-$, chosen uniformly at random, and gives one qubit to each party. The round is won if $a\oplus b=1$ when the state is the singlet and $a\oplus b=0$ otherwise.
\item[(ii)] With probability $1-q$, he plays a \emph{bias round}. He chooses one of the two parties uniformly at random and gives that party the state $\ket{k}$, with $k\in\{0,1\}$ uniformly random; the other party receives $\ket{l}$, with $l\in\{0,1\}$ uniformly random. The round is won if the chosen party's bit equals $k$.
\end{enumerate}
Singlet rounds reward outputs whose parity is coordinated across the two laboratories, while bias rounds reward outputs that carry information about the local inputs.
 
\paragraph{The score.}
For a binary-output Q--C box $M$, the winning probability in a singlet round is
\begin{equation}\label{eq:S}
S(M):=\frac14\sum_{a,b}\Tr\!\left[M_{ab}\,\Omega_{a\oplus b}\right],
\end{equation}
since $\Phi^++\Phi^-+\Psi^+=\Omega_0$ and $\Psi^-=\Omega_1$. For a no-signaling box with marginals $M^A_a\ox\mathbb{I}$ and $\mathbb{I}\ox M^B_b$, the probability that Alice's bit equals $k$ when she receives $\ket k$ is $P^Z_A=\frac12\sum_k\bra{k}M^A_k\ket{k}$, independently of Bob's input, and similarly for Bob. The winning probability in a bias round is therefore $\frac12(P^Z_A+P^Z_B)=\frac12+\frac12T(M)$, where
\begin{align}\label{eq:T}
T(M)&:=\left(P^Z_A-\tfrac12\right)+\left(P^Z_B-\tfrac12\right)\nonumber\\
&=\frac18\sum_{a,b}\Tr\!\left[M_{ab}\left((-1)^aZ_A+(-1)^bZ_B\right)\right]
\end{align}
measures how much better than a coin flip the outputs reveal the $Z$-labels of the inputs. The overall winning probability is $P_{\mathrm{win}}(M)=q\,S(M)+(1-q)\left[\frac12+\frac12T(M)\right]$, which we write as
\begin{equation}\label{eq:Pwin}
P_{\mathrm{win}}(M)=\frac{1-q}{2}+q\,J_\mu(M),\qquad \mu=\frac{1-q}{2q},
\end{equation}
with the score
\begin{equation}\label{eq:J}
J_\mu(M):=S(M)+\mu\,T(M).
\end{equation}
Up to an affine rescaling, $J_\mu$ is thus the winning probability of the task, and $J_\mu(M)\le1$ is equivalent to $P_{\mathrm{win}}(M)\le\frac{1+q}{2}$. This value has a simple meaning: it is attained by the XOR-shared singlet test $M_{ab}(0)=\frac12\Omega_{a\oplus b}$, which wins every singlet round and, its outputs being uniformly random, half of the bias rounds. Finally, since $\Psi^-=\frac14(\mathbb{I}-\sigma_x\ox\sigma_x-\sigma_y\ox\sigma_y-\sigma_z\ox\sigma_z)$, the score $J_\mu$ is a fixed linear combination of the statistics $P(a,b\mid\omega_A^s,\omega_B^t)$ on the six Pauli eigenstates. It can therefore also be estimated with trusted product inputs only, as a semi-quantum payoff functional of the type considered in Sec.~\ref{sec:prelim}.
 
\paragraph{Assumptions.}
We bound the winning probability of every strategy satisfying the following assumptions.
\begin{enumerate}
\item[(A1)] Alice and Bob do not communicate. They may share a quantum state $\omega$ of arbitrary finite dimension.
\item[(A2)] Each party performs a local quantum measurement on its input qubit and its share of $\omega$, obtaining a classical outcome, $u$ for Alice and $v$ for Bob.
\item[(A3)] The outputs are produced from these outcomes by a classical no-signaling box $K(a,b\mid u,v)$ with binary outputs, for instance by any wiring of PR boxes.
\end{enumerate}
The referee's inputs are trusted. The measurements produced by such strategies are exactly the elements of $\cF$ in Eq.~\eqref{eq:setF}.
 
\subsubsection{Non-genuine bound.}
 
\begin{theorem}\label{thm:main}
Let $q\ge q^\ast:=\frac{4+\sqrt2}{7}\approx0.773$. Every strategy satisfying (A1)--(A3) wins the task with probability at most $\frac{1+q}{2}$. Equivalently, every non-genuine binary-output Q--C box $M\in\cF$ on two qubits satisfies
\begin{equation}
J_\mu(M)\le 1\qquad\text{for all }0\le\mu\le\sin^2(\pi/8).
\end{equation}
\end{theorem}
 
\begin{figure}
     \centering
     \includegraphics[width=\linewidth]{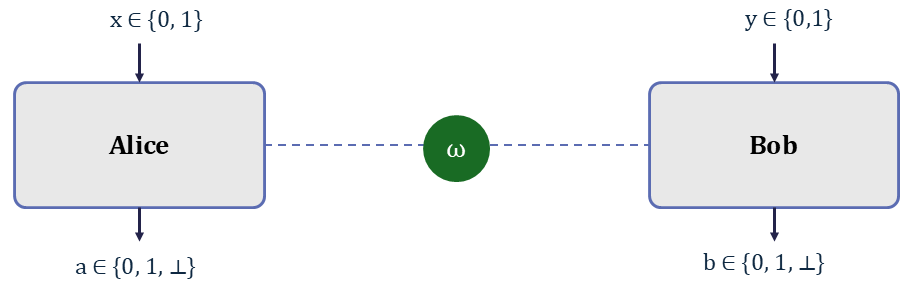}
    \caption{The CHSH game with aborts. A referee sends uniformly random bits
$x$ and $y$ to Alice and Bob, who share a state $\omega$. Each player either
answers with a bit, $a,b\in\{0,1\}$, or aborts ($\perp$). A round is won only if
both players answer and $a\oplus b=x\cdot y$. Lemma~\ref{lem:chsh-abort} shows
that $P(\text{both answer and win})\le\cos^2(\pi/8)\cdot\frac12(P_A+P_B)$, where
$P_A$ and $P_B$ are the players' probabilities of answering.}
     \label{fig:chsh abort}
 \end{figure}

The two statements are equivalent by Eq.~\eqref{eq:Pwin}, since $\mu=\frac{1-q}{2q}\le\sin^2(\pi/8)$ exactly when $q\ge\frac{1}{1+2\sin^2(\pi/8)}=q^\ast$. In words, no strategy built from entanglement and no-signaling boxes outperforms the XOR-shared singlet test once singlet rounds are sufficiently frequent. The proof uses two ingredients. The first is the vertex structure of Lemma~\ref{lem:vertices}, of which we only need the first part: for each of its inputs, an extremal box returns to each party either a fixed bit or a uniformly random bit. The second is a version of Tsirelson's bound~\cite{chsh1969,tsirelson1980} that allows the players to abort (Fig. \ref{fig:chsh abort}).

\begin{lemma}[CHSH with aborts]\label{lem:chsh-abort}
Alice and Bob receive independent, uniformly random bits $x,y$, and each outputs $0$, $1$, or $\perp$ (abort), using a shared state $\rho$ and local POVMs $\{M^x_0,M^x_1,M^x_\perp\}$ and $\{N^y_0,N^y_1,N^y_\perp\}$. Let
\[
P_A(d):=\tfrac12\sum_x\Tr\!\left[(M^x_0+M^x_1)\rho_A\right]
\]
be the probability that Alice does not abort, and define $P_B(d)$ likewise. Let
\[
P(dd\wedge\mathrm{win}):=\frac14\sum_{x,y}\sum_{\substack{a,b\in\{0,1\}\\a\oplus b=xy}}\Tr\!\left[(M^x_a\ox N^y_b)\rho\right]
\]
be the probability that neither party aborts and the CHSH condition holds. Then
\begin{equation}\label{eq:chsh-abort}
P(dd\wedge\mathrm{win})\le\cos^2(\pi/8)\cdot\tfrac12\left[P_A(d)+P_B(d)\right].
\end{equation}
\end{lemma}
 
Without aborts, Eq.~\eqref{eq:chsh-abort} reduces to Tsirelson's bound. The lemma states that aborting cannot raise the winning rate per answer above the Tsirelson value; the bound is attained by the Tsirelson strategy, also when combined with jointly correlated aborts. The proof is given in Appendix~\ref{app:chsh}.
 
\begin{proof}[Proof of Theorem~\ref{thm:main}]
Fix a strategy, that is, $M\in\cF$ with $M_{ab}=\sum_{u,v}K(a,b|u,v)G_{uv}$. The winning probability is linear in the box $K$, and every no-signaling box is a convex mixture of extremal ones, which the parties could select using shared randomness. It therefore suffices to consider extremal boxes. For such a box, each of Alice's outcomes $u$ is of one of two kinds. Either the box always returns the same bit to her, in which case we say that Alice \emph{answers} with that bit, or it returns a uniformly random bit, in which case we say that she \emph{abstains}, since a uniformly random bit carries no information about her input. The same holds for Bob.
 
Whether a party answers, and with which bit, depends only on its own outcome. Each party may therefore coarse-grain its measurement into one with three outcomes: the answers $0$ and $1$, and the abstention $\ast$. Explicitly, with $\mathcal{U}_\alpha$ the set of Alice's outcomes of kind $\alpha\in\{0,1,\ast\}$ and $\mathcal{V}_\beta$ the analogous sets for Bob, the coarse-grained POVMs $\tilde E_\alpha=\sum_{u\in\mathcal{U}_\alpha}E_u$ and $\tilde F_\beta=\sum_{v\in\mathcal{V}_\beta}F_v$ define, by (G3), a LOSE measurement $\tilde G_{\alpha\beta}$ with the same shared state. Two of its features will matter. The first is the \emph{answering rates}
\begin{equation}
P_A:=\tfrac12\sum_{a\in\{0,1\}}\Tr g^A_a,\qquad P_B:=\tfrac12\sum_{b\in\{0,1\}}\Tr g^B_b,
\end{equation}
where $g^A_\alpha\ox\mathbb{I}=\sum_\beta\tilde G_{\alpha\beta}$ and $\mathbb{I}\ox g^B_\beta=\sum_\alpha\tilde G_{\alpha\beta}$ by (G2). $P_A$ is the probability that Alice answers when her input qubit is maximally mixed, whatever Bob's input. In both kinds of round, each input qubit is maximally mixed on average, so $P_A$ and $P_B$ are the answering probabilities in either kind of round. The second feature is
\begin{equation}
W:=\frac14\sum_{a,b\in\{0,1\}}\Tr\!\left[\tilde G_{ab}\,\Omega_{a\oplus b}\right],
\end{equation}
the probability that, in a singlet round, both parties answer and their answers have the correct parity.
 
Consider first a singlet round, and let $\pi_{\mathrm{aa}}$, $\pi_{\mathrm{a}\ast}$, $\pi_{\ast\mathrm{a}}$ and $\pi_{\ast\ast}$ be the probabilities that both parties answer, that only Alice answers, that only Bob answers, and that both abstain. If both answer, the box passes their answers on, and the round is won with probability $W$ in total. If exactly one party answers, the outputs are a fixed bit and a uniformly random bit, so their parity is uniformly random and the round is won with probability $\frac12$, whatever the input. If both abstain, the round is won with probability at most $1$. Hence $S(M)\le W+\frac12(\pi_{\mathrm{a}\ast}+\pi_{\ast\mathrm{a}})+\pi_{\ast\ast}$. Since $\pi_{\mathrm{aa}}+\pi_{\mathrm{a}\ast}=P_A$, $\pi_{\mathrm{aa}}+\pi_{\ast\mathrm{a}}=P_B$ and the four probabilities sum to one, this reads
\begin{equation}\label{eq:S-bound}
S(M)\le1+W-\tfrac12(P_A+P_B).
\end{equation}
 
Consider next a bias round in which Alice is chosen and receives $\ket k$. If she abstains, her bit equals $k$ with probability $\frac12$; if she answers, with probability at most $1$. Her probability of returning $k$ therefore exceeds $\frac12$ by at most half her answering probability, $P^Z_A-\frac12\le\frac12P_A$, and likewise $P^Z_B-\frac12\le\frac12P_B$. Hence
\begin{equation}\label{eq:T-bound}
T(M)\le\tfrac12(P_A+P_B).
\end{equation}
Combining Eqs.~\eqref{eq:S-bound} and \eqref{eq:T-bound},
\begin{equation}\label{eq:budget}
J_\mu(M)\le1+W-(1-\mu)\cdot\tfrac12(P_A+P_B).
\end{equation}
Relative to the XOR-shared singlet test, which always abstains and scores exactly $1$, every unit of answering probability thus costs at least $1-\mu$, and the only possible gain is $W$.
 
It remains to bound $W$, and here the task reduces to the CHSH game. A uniformly random Bell state can be prepared from a shared $\Phi^+$ on $A_1B_1$ by local operations: given uniformly random bits $x$ and $y$, Alice applies $Z^x$ to $A_1$ and Bob applies $X^y$ to $B_1$, which yields $\Phi^+$, $\Phi^-$, $\Psi^+$ or $\Psi^-$ (up to phases) for $(x,y)=(0,0),(1,0),(0,1),(1,1)$. The singlet thus occurs exactly when $x=y=1$, so the singlet-round condition on the parity is the CHSH condition $a\oplus b=xy$. Consider therefore the CHSH strategy with shared state $\Phi^+_{A_1B_1}\ox\omega_{A_2B_2}$ in which, on inputs $x$ and $y$, Alice measures $M^x_\alpha=(Z^x\ox\mathbb{I})\tilde E_\alpha(Z^x\ox\mathbb{I})$ on $A_1A_2$ and Bob measures $N^y_\beta=(\mathbb{I}\ox X^y)\tilde F_\beta(\mathbb{I}\ox X^y)$ on $B_2B_1$, aborting whenever they abstain. Its probability of no abort and a win is exactly $W$. Since Alice's reduced state $\frac12\mathbb{I}\ox\omega_{A_2}$ is invariant under $Z^x$, her probability of not aborting is $P_A$, and likewise Bob's is $P_B$. Lemma~\ref{lem:chsh-abort} gives
\begin{equation}
W\le\cos^2(\pi/8)\cdot\tfrac12(P_A+P_B).
\end{equation}
For $\mu\le\sin^2(\pi/8)$ we have $1-\mu\ge\cos^2(\pi/8)$, so Eq.~\eqref{eq:budget} yields $J_\mu(M)\le1$ for every extremal box, and hence for every $M\in\cF$.
\end{proof}
 
\begin{remark}[Theorem~\ref{thm:main} as a trade-off]\label{rem:tradeoff}
Taking $\mu=\sin^2(\pi/8)$, Theorem~\ref{thm:main} states that every $M\in\cF$ with $T(M)\ge0$ obeys
\begin{equation}\label{eq:tradeoff}
S(M)\le1-\sin^2(\pi/8)\,T(M).
\end{equation}
Within $\cF$, local information about the inputs can only be bought with a \emph{linear} loss of singlet-detection performance. The bound is tight at $T=0$: the XOR-shared singlet test $M(0)$ abstains on every outcome, so $P_A=P_B=W=0$ and equality holds in Eq.~\eqref{eq:budget}. The threshold $\sin^2(\pi/8)$ is where the two estimates used in the proof, Tsirelson's bound for the joint answers and the bias estimate~\eqref{eq:T-bound}, exactly balance.
\end{remark}
 
\subsubsection{A genuine NS quantum measurement.}
 
\begin{theorem}[Biased singlet detector]\label{thm:detector}
For $0\le t\le1$, let $\ket{w_{01}}=(1+t)\ket{01}-(1-t)\ket{10}$ and $\ket{w_{10}}=(1-t)\ket{01}-(1+t)\ket{10}$, and define
\begin{align}
M_{00}(t)&=\tfrac{1+t}{2}\proj{00}+\tfrac{1-t}{2}\proj{11}+\tfrac{1-t^2}{2}\Psi^+,\nonumber\\
M_{11}(t)&=\tfrac{1-t}{2}\proj{00}+\tfrac{1+t}{2}\proj{11}+\tfrac{1-t^2}{2}\Psi^+,\nonumber\\
M_{01}(t)&=\tfrac14\proj{w_{01}},\qquad M_{10}(t)=\tfrac14\proj{w_{10}}.
\end{align}
Then:
\begin{enumerate}
\item[(i)] $M(t)$ is a POVM: $M_{ab}(t)\ge0$ and $\sum_{ab}M_{ab}(t)=\mathbb{I}$;
\item[(ii)] $M(t)$ is no-signaling, with $M_{a0}+M_{a1}=\frac12(\mathbb{I}+(-1)^at Z)\ox\mathbb{I}$ and $M_{0b}+M_{1b}=\mathbb{I}\ox\frac12(\mathbb{I}+(-1)^bt Z)$;
\item[(iii)] $S(M(t))=1-\frac{t^2}{4}$, $T(M(t))=t$, and hence $J_\mu(M(t))=1-\frac{t^2}{4}+\mu t$.
\end{enumerate}
Consequently, for every $0<t<2-\sqrt2$, $M(t)$ is a genuine Q--C box: a valid no-signaling quantum measurement that cannot be realized by shared entanglement of any finite dimension, followed by local measurements and any classical no-signaling box acting on the local outcomes. In particular, it cannot be realized with any finite number of PR boxes.
\end{theorem}
 
\begin{proof}
Properties (i)--(iii) are verified in Appendix~\ref{app:detector}. Take $\mu=\sin^2(\pi/8)$. Then $J_\mu(M(t))>1$ if and only if $\mu t>t^2/4$, i.e., $0<t<4\sin^2(\pi/8)=2-\sqrt2\approx0.586$. If $M(t)$ belonged to $\cF$, Theorem~\ref{thm:main} would give $J_\mu(M(t))\le1$, a contradiction. The final statement follows because any wiring of PR boxes acting on the local outcomes is a no-signaling box, so the resulting measurement lies in $\cF$.
\end{proof}

The name reflects the parity of the outputs: since $M_{01}+M_{10}=\Psi^-+t^2\Psi^+$, the event $a\oplus b=1$ occurs with certainty on the singlet and never on $\Phi^\pm$, and its only error is a false positive on $\Psi^+$ with probability $t^2$, which accounts for $S(M(t))=1-\frac{t^2}{4}$. This imperfection is unavoidable: if $M_{01}+M_{10}=\Psi^-$ exactly, then $M_{01}=c\,\Psi^-$ and $M_{00}\ket{\psi^-}=0$, so Alice's marginal satisfies $(M^A_0\ox\mathbb{I})\ket{\psi^-}=c\ket{\psi^-}$, which forces $M^A_0=c\,\mathbb{I}$. A perfect singlet detector therefore has unbiased marginals, and $M(t)$ trades a small leakage on $\Psi^+$ for a local bias $t$.

\begin{figure}
    \centering
    \includegraphics[width=\linewidth]{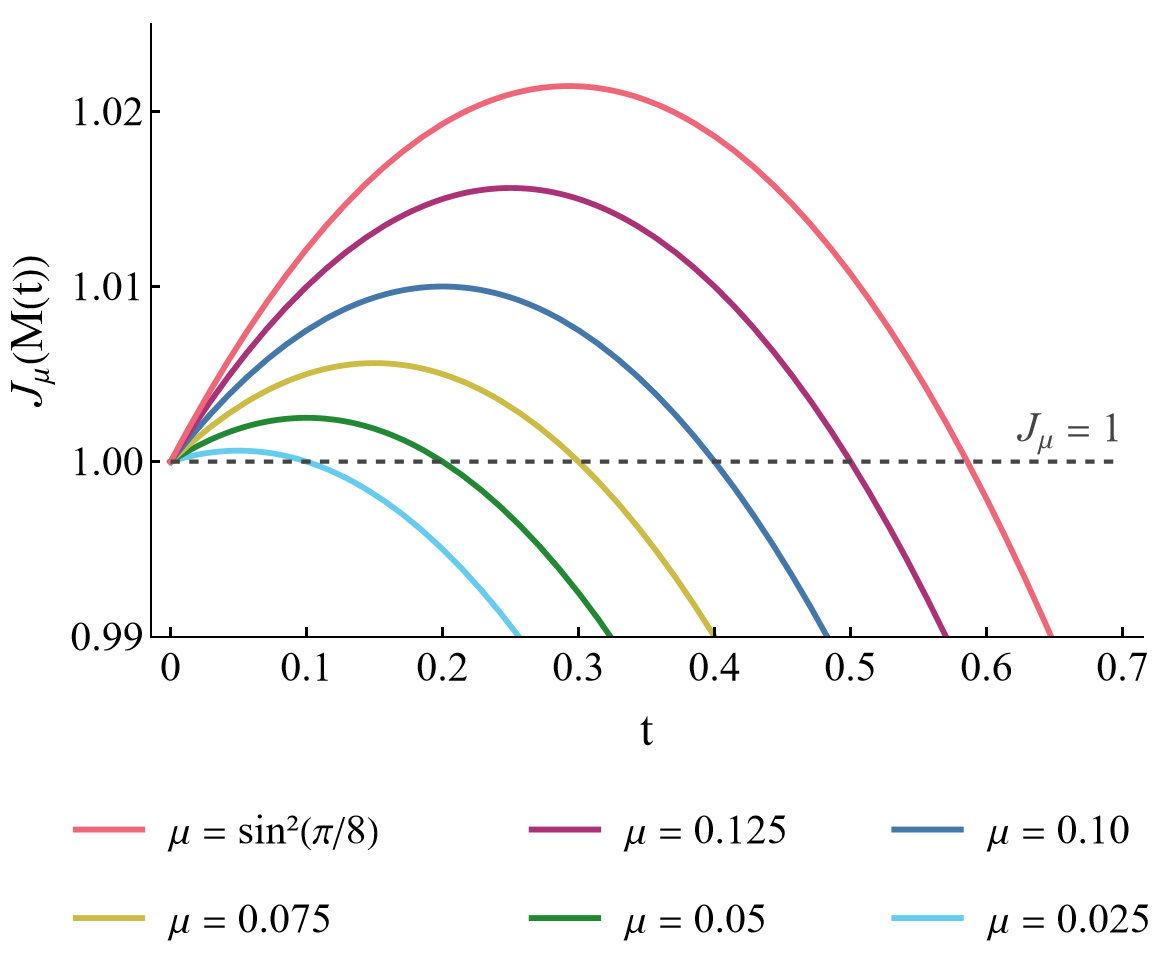}
    \caption{Witness value $J_\mu(M(t))=1-\frac{t^2}{4}+\mu t$ of the biased
singlet detector as a function of the bias $t$, for several values of
$\mu\le\sin^2(\pi/8)$. Every element of $\cF$ satisfies $J_\mu\le1$
(Theorem~\ref{thm:main}), so the parts of the curves above the dotted line certify that
$M(t)$ is genuine. For each $\mu$, the violation occurs for $0<t<4\mu$ and is
largest at $t=2\mu$, where $J_\mu=1+\mu^2$; for $\mu=\sin^2(\pi/8)$ it covers
$0<t<2-\sqrt2$, with maximum $1+\sin^4(\pi/8)\approx1.021$.}
    \label{fig:plot J}
\end{figure}

The detector escapes the trade-off~\eqref{eq:tradeoff} because it pays for local information only \emph{quadratically}: $T(M(t))=t$ at the cost $1-S(M(t))=t^2/4$. In the language of the proof, a vertex box must decide, outcome by outcome, whether to answer or to abstain, whereas $M(t)$ produces outputs that are slightly biased by the local input and still almost perfectly correlated in parity. For small $t$ the quadratic cost is below the linear cost that every element of $\cF$ must pay, which is why the violation appears for all $0<t<2-\sqrt2$.

Fig.~\ref{fig:plot J} shows $J_\mu(M(t))$ as a function of $t$ for several values of $\mu$. For $\mu=\sin^2(\pi/8)$ the violation is largest at $t=2\sin^2(\pi/8)=1-\frac{1}{\sqrt2}$, where $J_\mu(M(t))=1+\sin^4(\pi/8)\approx1.0214$. A semidefinite program over all positive no-signaling two-qubit POVMs with binary outputs shows numerically that this is also the maximum of $J_{\sin^2(\pi/8)}$ over that set.
 
At $t=0$, $M_{ab}(0)=\frac12\Omega_{a\oplus b}$: the outputs are uniformly random and their parity flags the singlet perfectly. This XOR-shared singlet test is the box of Theorem~\ref{thm:PR-sim} up to local relabelings: since $(\mathbb{I}\ox XZ)\ket{\psi^-}=-\ket{\Phi^+}$, one has $M_{ab}(0)=U^\dagger E_{a,b\oplus1}U$ with $U=\mathbb{I}\ox XZ$, so Bob applies $XZ$ to his input, runs the protocol of Theorem~\ref{thm:PR-sim}, and flips his output. Hence $M(0)\in\cF$ with $S(M(0))=1$, $T(M(0))=0$, and Theorem~\ref{thm:main} is tight. The family $M(t)$ leaves $\cF$ as soon as $t>0$. For LOSE alone the bound is much stronger:
 
\begin{corollary}\label{cor:LOSE-S}
Every LOSE measurement $G$ with binary outputs satisfies $S(G)\le\cos^2(\pi/8)$.
\end{corollary}
\begin{proof}
Embed $G$ in the CHSH game used in the proof of Theorem~\ref{thm:main}, now without aborts: $S(G)=P(\mathrm{win})$ in a CHSH strategy, which is at most $\cos^2(\pi/8)$ by Lemma~\ref{lem:chsh-abort} with $P_A(d)=P_B(d)=1$.
\end{proof}
 
Corollary~\ref{cor:LOSE-S} gives a second, quantitative proof that $M(0)$, and hence correlation assistance, lies beyond LOSE.

\subsection{Genuine NS Q--C boxes beyond quantum measurements}\label{sec:BQS}

Every element of the free set $\cF$ is a positive measurement [Eq.~\eqref{eq:NG-positive}], and in Sec.~\ref{sec:positive} we have seen that positivity is not the only obstruction to non-genuineness. In this subsection we turn to the complementary situation and consider Q--C boxes that lie outside the set of quantum measurements altogether. Such boxes arise naturally in theories that are locally quantum but admit bipartite states beyond quantum theory. In this context it is worth mentioning the work of Lobo \emph{et al.}~\cite{lobo2022certifying}, who studied states that are positive on pure tensors (POPT) without being positive semidefinite, and showed that their beyond-quantum nature can be certified in Buscemi's semi-quantum scenario. Here we show that the Q--C boxes generated by such beyond-quantum states are genuine (Theorem~\ref{thm:BQS}). More particularly, we consider the family $W_p$, obtained by mixing the partial transpose of the Bell projector with white noise, and let each party measure $\{\Phi^+,\mathbb{I}-\Phi^+\}$ on its input and its share of $W_p$. The resulting box is no-signaling and assigns non-negative probabilities to all product inputs, but one of its effective operators is not positive. A semi-quantum payoff functional, evaluated on product inputs drawn from the six Pauli eigenstates, then takes a strictly negative value for $p>\frac13$, whereas positivity forces it to be non-negative for every non-genuine box. In contrast to the biased singlet detector, whose genuineness rests on the CHSH game with aborts, the argument here uses positivity alone.

\begin{theorem}\label{thm:BQS}
There exist quantum-to-classical no-signaling boxes beyond quantum measurements that are \emph{genuine}.
\end{theorem}
 
\begin{proof}
We consider the semi-quantum game introduced in~\cite{lobo2022certifying}. The authors classify a family of states labelled as beyond-quantum states (BQS). These are states that are positive over pure tensors (POPT) and they satisfy the following inclusion in the semi-quantum scenario:
\[
\mathcal{L} \subsetneq \mathcal{Q} \subsetneq BQS.
\]
 
Let us define the bipartite operator
\[
W_p := p\,\Gamma\!\left(|\Phi^+\rangle\langle\Phi^+|\right) + (1-p)\frac{\mathbb{I}_4}{4},
\qquad p \in [0,1],
\]
where $|\Phi^+\rangle = \tfrac{1}{\sqrt{2}}(|00\rangle + |11\rangle)$ and $\Gamma$ denotes partial transposition. Since $\Gamma(\proj{\Phi^+})$ is half the swap operator, $W_p$ is real and symmetric, $W_p^T=W_p$, and it has eigenvalue $\frac{1+p}{4}$ on the symmetric subspace and $\frac{1-3p}{4}$ on the singlet. Hence $W_p$ is a beyond-quantum state if and only if $p > \frac{1}{3}$.
 
Consider the singlet state
\[
|\psi^-\rangle = \frac{|01\rangle - |10\rangle}{\sqrt{2}} \in \mathbb{C}^2 \otimes \mathbb{C}^2.
\]
A direct computation shows that
\[
\operatorname{Tr}\!\left( |\psi^-\rangle\langle\psi^-|\, W_p \right) = \frac{1-3p}{4}< 0
\quad \text{whenever } p > \frac{1}{3},
\]
so that $|\psi^-\rangle$ serves as a witness detecting the beyond-quantum nature of $W_p$.
 
\medskip
 
We now define a semi-quantum no-signaling box where the quantum inputs are
\[
\omega_A^{s} = P_s, \qquad \omega_B^{t} = P_t,
\]
with labels
\[
s,t \in \{x,y,z,\bar{x},\bar{y},\bar{z}\}.
\]
Here, for $i \in \{x,y,z\}$, $P_i$ denotes the projector onto the $+1$ eigenstate of $\sigma_i$, and for $\bar{i}$ the projector onto the $-1$ eigenstate.
 
The average payoff functional is defined as
\[
I_{\mathrm{sq}} := \sum_{s,t} \beta_{s,t}\,
p\!\left(1,1 \mid \omega_A^{s}, \omega_B^{t}\right),
\]
with coefficients given by
\begin{align*}
\beta_{x,x} &= \beta_{\bar{x},\bar{x}} = \beta_{y,y} = \beta_{\bar{y},\bar{y}} = -\tfrac{1}{4}, \\
\beta_{x,\bar{x}} &= \beta_{\bar{x},x} = \beta_{y,\bar{y}} = \beta_{\bar{y},y} = +\tfrac{1}{4}, \\
\beta_{z,\bar{z}} &= \beta_{\bar{z},z} = \tfrac{1}{2},
\end{align*}
and $\beta_{s,t} = 0$ otherwise. Since $P_i-P_{\bar i}=\sigma_i$, the payoff operator is
\begin{align}\label{eq:chi}
\chi&:=\sum_{s,t}\beta_{s,t}\,\omega_A^s\ox\omega_B^t\nonumber\\
&=\tfrac14\left(\mathbb{I}-\sigma_x\ox\sigma_x-\sigma_y\ox\sigma_y-\sigma_z\ox\sigma_z\right)=\proj{\psi^-},
\end{align}
so for any Q--C box whose $(1,1)$ element is $M_{11}$,
\begin{equation}\label{eq:Isq-op}
I_{\mathrm{sq}}=\Tr[M_{11}\,\chi]=\bra{\psi^-}M_{11}\ket{\psi^-}.
\end{equation}
 
\medskip
 
Suppose that Alice and Bob share the operator $W_p$ with $p > \frac{1}{3}$. They perform the binary measurements
\[
\{ P^+_{AA_o},\, \mathbb{I} - P^+_{AA_o} \}, 
\qquad
\{ P^+_{BB_o},\, \mathbb{I} - P^+_{BB_o} \},
\]
where $P^+ = |\Phi^+\rangle\langle\Phi^+|$. They output $1$ when the projector $P^+$ clicks. Then
\begin{align*}
p(1,1\mid\omega_A^s,\omega_B^t)&=\tfrac14\Tr\!\left[W_p\left(\omega_A^{s\,T}\ox\omega_B^{t\,T}\right)\right]\\
&=\tfrac14\Tr\!\left[W_p\left(\omega_A^{s}\ox\omega_B^{t}\right)\right],
\end{align*}
using $W_p^T=W_p$, so the effective $(1,1)$ element is $H_{11}=\frac14W_p$ (see also Sec.~\ref{sec:robustness}). By Eq.~\eqref{eq:Isq-op}, the payoff evaluates to
\begin{eqnarray}
    I_{\mathrm{sq}}(W_p)
= \frac{1}{4}\operatorname{Tr}\!\left(|\psi^-\rangle\langle\psi^-|\, W_p\right)
= \frac{1-3p}{16} < 0,
\end{eqnarray}
for all $p > \tfrac{1}{3}$.
 
\medskip
 
We now prove that this behaviour cannot be reproduced by any \emph{non-genuine} construction, i.e., by concatenating a quantum-classical (Q--C) box with any classical no-signaling (C--C) box, including all 24 vertices of the $(2,2,2,2)$ no-signaling polytope and their convex mixtures. For any such construction, $M_{11}=\sum_{u,v}K(1,1\mid u,v)\,G_{uv}$ with $K(1,1\mid u,v)\ge0$ and $G_{uv}\ge0$ by (G1), so $M_{11}\ge0$ [Eq.~\eqref{eq:NG-positive}]. Since $\chi=\proj{\psi^-}\ge0$, Eq.~\eqref{eq:Isq-op} gives
\[
I_{\mathrm{sq}}^{\mathrm{NG}}=\bra{\psi^-}M_{11}\ket{\psi^-}\ge 0.
\]
For example, for the PR vertex $a\oplus b=uv$, the box outputs $(1,1)$ with probability $\frac12$ on the inputs $(0,0),(0,1),(1,0)$, giving $M_{11}=\frac12(G_{00}+G_{01}+G_{10})\ge0$.
 
We conclude that the semi-quantum correlations generated by $W_p$ (for $p > \tfrac{1}{3}$) achieve a strictly negative value of the payoff, while any non-genuine construction yields a non-negative value. Hence such quantum-to-classical no-signaling boxes are necessarily \emph{genuine}.
\end{proof}
 
The argument above uses only the positivity~\eqref{eq:NG-positive} of non-genuine boxes, and the genuine box it exhibits has a non-positive effective operator. In Sec.~\ref{sec:positive} we show that positivity is not the only obstruction.

\section{Free robustness of genuine boxes}\label{sec:robustness}

Having established that genuine boxes exist, it is natural to ask how far they lie from the free set $\cF$. To this end we define the free robustness of a box $M$ as
\begin{equation}\label{eq:free-rob}
  R_{\cF}(M):=\inf_{G\in\cF}\Big\{r\ge0:\ \tfrac{1}{1+r}\,(M+rG)\in\cF\Big\}.
\end{equation}
In other words, $R_{\cF}(M)$ is the smallest weight of a free box that must be mixed into $M$ to make the
mixture free; it vanishes exactly for $M\in\cF$.
\paragraph{Biased singlet detector.}
Suppose that $\frac{1}{1+r}(M(t)+rG)\in\cF$ for some $G\in\cF$. Since $J_\mu$ is
linear, Theorem~\ref{thm:main} gives $J_\mu(M(t))+r\,J_\mu(G)\le1+r$. Moreover,
every measurement $G$ satisfies $S(G)\ge0$, being a winning probability, and
$T(G)\ge-1$, since $P^Z_A-\frac12\ge-\frac12$ and $P^Z_B-\frac12\ge-\frac12$; hence
$J_\mu(G)\ge-\mu$. Therefore
\begin{equation}\label{eq:robustness-J}
  R_{\cF}\big(M(t)\big)\ \ge\ \frac{J_\mu(M(t))-1}{1+\mu}
  \ =\ \frac{\mu t-t^2/4}{1+\mu}
\end{equation}
 for all $0\le\mu\le\sin^2(\pi/8)$.

\paragraph{Beyond-quantum boxes.}
Let $H$ be the box of Theorem~\ref{thm:BQS}: Alice and Bob share $W_p$ on
$A_2B_2$, measure $\{\Phi^+,\mathbb{I}-\Phi^+\}$ on $A_1A_2$ and on $B_2B_1$, and
output $1$ when $\Phi^+$ clicks. Since $W_p^T=W_p$ and
$\Tr_{A_2}W_p=\Tr_{B_2}W_p=\frac12\mathbb{I}$, the effective operators on $A_1B_1$,
with $P(a,b|s,t)=\Tr[H_{ab}(\omega_A^s\ox\omega_B^t)]$, are
\begin{align}
  H_{11}&=\tfrac14W_p,\qquad H_{01}=H_{10}=\tfrac14(\mathbb{I}-W_p),\nonumber\\
  H_{00}&=\tfrac12\mathbb{I}+\tfrac14W_p .
\end{align}
The operator $H_{11}$ has eigenvalue $\frac{1+p}{16}$ on the symmetric subspace and
$\frac{1-3p}{16}$ on the singlet, which is negative for $p>\frac13$.

Suppose that $\frac{1}{1+r}(H+rG)\in\cF$ for some $G\in\cF$. By
Eq.~\eqref{eq:NG-positive} its $(1,1)$ element is positive, so
$\bra{\psi^-}H_{11}\ket{\psi^-}+r\bra{\psi^-}G_{11}\ket{\psi^-}\ge0$. Since $G$ is a
measurement, $G_{11}\le\mathbb{I}$, and therefore
\begin{equation}\label{eq:robustness-BQS}
  R_{\cF}(H)\ \ge\ \frac{3p-1}{16}.
\end{equation}

\section{Discussion}\label{sec:discussion}
 
\begin{figure}
    \centering
    \includegraphics[width=\linewidth]{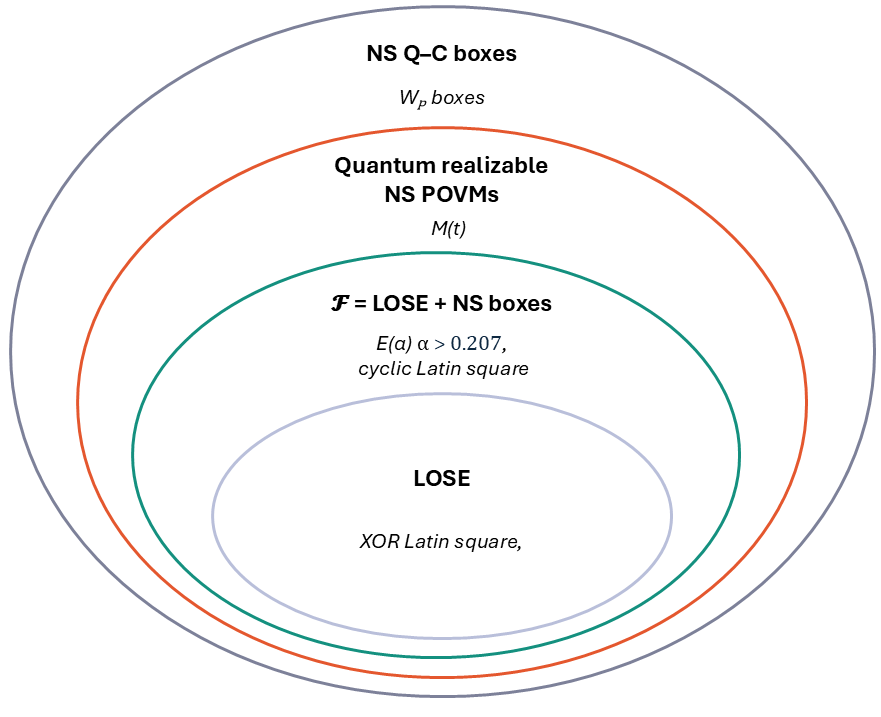}
    \caption{The hierarchy of no-signaling Q--C boxes established in this work,
$\mathrm{LOSE}\subsetneq\cF\subsetneq\{\text{NS POVMs}\}
\subsetneq\{\text{NS Q--C boxes}\}$. The XOR-type Latin-square Bell measurement is LOSE
(Theorem~\ref{thm:xor-lose}). The measurements $E^{(\alpha)}$ with
$\alpha>\frac{\sqrt2-1}{2}\approx0.207$ (Theorems~\ref{thm:alpha}
and~\ref{thm:PR-sim}) and the cyclic-type Latin-square Bell measurement
(Theorems~\ref{thm:cyclic} and~\ref{thm:cyclic-pr}) lie in $\cF$ but not in
LOSE. The biased singlet detector $M(t)$ with $0<t<2-\sqrt2$ is a valid
no-signaling measurement outside $\cF$ (Theorem~\ref{thm:detector}). The boxes
generated by the beyond-quantum operators $W_p$ with $p>\frac13$ are
no-signaling but not positive, and hence not quantum measurements
(Theorem~\ref{thm:BQS}).}
    \label{fig:ns set}
\end{figure}

In this work we study which no-signaling Q--C boxes can be implemented by distant parties who share entanglement and, possibly, classical no-signaling correlations, but cannot communicate. For two-qubit boxes with binary outputs, our results establish the strict hierarchy
\begin{align}
\mathrm{LOSE}\subsetneq\cF&\subsetneq\{\text{NS POVMs}\}\nonumber\\
&\subsetneq\{\text{NS Q--C boxes}\},
\end{align}
as depicted in Fig.~\ref{fig:ns set}. The first inclusion is strict by Theorems~\ref{thm:alpha} and~\ref{thm:PR-sim}, or alternatively by Corollary~\ref{cor:LOSE-S} together with $M(0)\in\cF$; the second by Theorem~\ref{thm:detector}; and the third by Theorem~\ref{thm:BQS}, whose box has a non-positive effective operator but is positive on product inputs.

It is instructive to compare these findings with the classical-input case. For two inputs per party, the vertices of the no-signaling polytope are the local deterministic boxes and the PR boxes, which interconvert~\cite{barrett2005}. For any finite number of inputs and binary outputs, all vertices are characterized and PR boxes simulate them all~\cite{jones2005,barrettpironio2005}; for more outputs, vertices with non-uniform marginals appear and PR-box sufficiency is open~\cite{jones2005}. Theorem~\ref{thm:detector} shows that the picture of the PR box as a unit of nonlocality does not carry over to measurements with quantum inputs: even unlimited entanglement and unlimited PR boxes, applied to the local outcomes, leave some valid no-signaling measurements out of reach. Importantly, the proof of Theorem~\ref{thm:main} makes the obstruction explicit. Where a C--C box creates nonlocal parity, its outputs are uniformly random and carry no information about the inputs; where the outputs carry information about the inputs, the box acts locally, and Tsirelson's bound, in the form of Lemma~\ref{lem:chsh-abort}, applies. The biased singlet detector requires both at once. This, in a sense, mirrors the limited nonlocality of quantum correlations observed by Popescu and Rohrlich in their seminal work~\cite{popescu1994}: there, quantum correlations fall short of what the no-signaling principle allows, whereas here entanglement and classical no-signaling boxes fall short of what no-signaling quantum measurements achieve.

In this context it is worth mentioning the referee-based localizability of Pauwels \emph{et al.}~\cite{pauwels2025}. There every joint measurement can be localized once enough entanglement is shared, and the only obstruction is the entanglement cost. Proposition~\ref{prop:referee} shows that this remains true for Latin-square boxes, whose marginals are maximally mixed. Boxes with biased marginals behave differently: as discussed in Remark~\ref{rem:referee}, the biased singlet detector is excluded from $\cF$ for shared states of every finite dimension, so its genuineness is not a matter of entanglement cost.

Before concluding, note that three restrictions should be kept in mind. First, the C--C boxes act on the final local outcomes only; adaptive protocols, in which the output of a box steers a later quantum measurement, are not covered. Second, the argument uses the binary-output vertex structure of Lemma~\ref{lem:vertices}; for more outcomes, the vertices of the post-processing polytope need not have marginals in $\{0,\frac12,1\}$~\cite{jones2005}, and the reduction to answers and abstentions in the proof of Theorem~\ref{thm:main} would require a different argument. Third, no bound depends on the dimension of the shared state, and Lemma~\ref{lem:chsh-abort} uses only operator inequalities; we therefore expect the results to extend to infinite dimensions and to the commuting-operator model, although we have not formalized LOSE in that setting.

\section{Conclusion}\label{sec:conclusion}
 
To summarize, we have studied which no-signaling quantum-to-classical boxes can be implemented by spatially separated parties who share entanglement and, possibly, classical no-signaling correlations, but cannot communicate. Without correlation assistance the possibilities are limited already for a single Bell projector: no LOSE protocol, with a shared state of any finite dimension, can produce a measurement element $\lambda\Phi^+$ with $\lambda>\frac14$, and this bound is attained by teleportation-type Bell measurements. Correlation assistance lifts this restriction. Local Bell measurements on a shared maximally entangled pair, followed by a box that checks the equality of the Bell labels and can be built from two PR boxes, reproduce exactly a measurement whose element $\frac12\Phi^+$ lies beyond the reach of LOSE. Our main result shows that this assistance nevertheless has a definite limit. We constructed a semi-quantum witness, evaluated with trusted product inputs drawn from the six Pauli eigenstates, which every non-genuine box obeys, and we showed that a one-parameter family of valid no-signaling two-qubit POVMs, the biased singlet detectors, violates it for $0<t<2-\sqrt2$. These measurements therefore cannot be implemented with shared entanglement of any finite dimension followed by any classical no-signaling box, and in particular by any number of PR boxes, acting on the local outcomes. Beyond-quantum operators $W_p$ provide further genuine boxes that are not even positive.

The central conclusion is that the PR box, a universal unit of nonlocality for no-signaling correlations with classical inputs and binary outputs, ceases to be universal once the inputs are quantum. The proof of Theorem~\ref{thm:main} locates the obstruction precisely. 
A classical box acting on measurement outcomes can create nonlocal parity only by randomizing the local outputs, and it can let the outputs carry information about the local inputs only by acting trivially; whatever the box does, the residual quantum task is a CHSH game with aborts and is subject to Tsirelson's bound. The biased singlet detector combines a slight local bias with almost perfect parity correlations, and it pays for the local information only quadratically in $t$, whereas every non-genuine box pays linearly [Eq.~\eqref{eq:tradeoff}]. Interestingly, this picture has a simple geometric form. The set $\cF$ is convex, since shared randomness can be included in the resource state, and it contains both endpoints of the family: $M(0)$ is the XOR-shared singlet test of Theorem~\ref{thm:PR-sim}, and $M(1)$ is the product of local $Z$ measurements. The straight segment between them therefore lies in $\cF$, while the curve $M(t)$ bulges out of $\cF$ near $t=0$.

Our work thus suggests viewing nonlocal measurements as a resource in their own right, distinct from nonlocal correlations. In the classical-input setting, the structure of the no-signaling polytope, the role of the PR box and the principles that single out Tsirelson's bound have been studied extensively. Our results show that the analogous questions for quantum inputs have different answers, and they call for a resource theory of genuine Q--C boxes, in which LOSE and classical no-signaling post-processing are free and quantities such as the free robustness of Sec.~\ref{sec:robustness} measure the cost of genuineness. The witness $J_\mu$ also suggests an operational route: it requires only trusted preparations of product states, as in Buscemi's semi-quantum scenario, and could serve to certify that a measurement device performs a genuinely nonlocal measurement, without assumptions on its internal workings or on the resources available to it. Furthermore, Lemma~\ref{lem:chsh-abort}, which bounds the CHSH winning rate per answer when the players may abort, may be of independent interest in the analysis of Bell experiments with inconclusive outcomes.

Our work also motivates several further questions. Our witness certifies genuineness of $M(t)$ only for $t<2-\sqrt2$, and we do not know whether the biased singlet detectors with $2-\sqrt2\le t<1$ belong to $\cF$; more generally, an exact characterization of $\cF$ for two qubits is lacking. Since the dimension of the shared state is unbounded, deciding membership in $\cF$ is not a finite problem, and it would be valuable to develop a convergent hierarchy of outer approximations, analogous to the Navascu\'es--Pironio--Ac\'in hierarchy for quantum correlations~\cite{npa2007}, together with inner approximations by explicit protocols. A second set of questions concerns the resources themselves. We have only considered C--C boxes acting on the final local outcomes, and it remains open whether adaptive protocols, in which the output of a box steers a later quantum measurement, can implement the biased singlet detector. One may also ask how much classical communication, or which other resource, must be added to reach it, and how many PR boxes are needed for the measurements in $\cF$; for instance, we do not know whether a single PR box suffices for the XOR-shared singlet test. For the beyond-quantum boxes of Sec.~\ref{sec:BQS}, we have derived the lower bound $R_{\cF}\ge\frac{3p-1}{16}$, but the exact free robustness remains to be determined. Finally, it may be interesting to explore whether our analysis, which relies on binary outputs through the vertex structure of Lemma~\ref{lem:vertices} and on two qubits, extends to more outputs, where the vertices of the no-signaling polytope are richer and PR-box sufficiency is open even for classical inputs~\cite{jones2005}, to higher-dimensional inputs, to more than two parties, and to the commuting-operator model. Such extensions would show how general the failure of the PR box as a unit of nonlocality is for quantum inputs.

\begin{acknowledgments}
H.K.S.V.\ is supported by the MICIN scholarship (FPI)
PREP2022-000456.  S.S.B.\ is supported by the Beatriu de Pin\'os programme
of the Ministry of Research and Universities of the Government of Catalonia,
grant No.~2024~BP~00267. We acknowledge support from MICINN grant PID2022-139099NBI00, with the support of FEDER funds, the Spanish Government with funding from European Union NextGenerationEU (PRTR-C17.I1), the Generalitat de Catalunya, the Ministry for Digital Transformation and of Civil Service of the Spanish Government through the QUANTUM ENIA project -Quantum Spain Project- through the Recovery, Transformation and Resilience Plan NextGeneration EU within the framework of the Digital Spain 2026.
\end{acknowledgments} 
\appendix
\section*{AI USE DISCLOSURE}
During the preparation of this work the authors used Claude Opus 5.5 (Anthropic) to
assist with the proofs of Theorems \ref{thm:LOSE} and \ref{thm:main}, and in editing the text. All results were verified by the
authors, who take full responsibility for the content of the article.

\section{Proof of Theorem ~\ref{thm:LOSE}}\label{app:lambda bound}

\begin{proof}
By the Schmidt decomposition theorem, the shared $d$-dimensional state can be written as 
\begin{equation}
\vert\psi\rangle_{A_2 B_2} = \sum_{i=0}^{d-1} \sqrt{c_i} \vert ii\rangle
\end{equation} 
where $c_i > 0$ (vanishing Schmidt coefficients can be removed by restricting $d$) and $\sum c_i = 1$. Let $C = \text{diag}(\sqrt{c_0}, \dots, \sqrt{c_{d-1}})$ be the Schmidt weight matrix, satisfying $\text{Tr}[C^2] = 1$. We express Alice's POVM $E$ and Bob's POVM $F$ as block matrices acting on their resource spaces, indexed by their qubit inputs:
\begin{eqnarray}
E &=& \sum_{a, a' \in \{0,1\}} \vert a\rangle\langle a'\vert_{A_1} \otimes E_{aa'},\nonumber \\
F &=& \sum_{b, b' \in \{0,1\}} \vert b\rangle\langle b'\vert_{B_1} \otimes F_{bb'}
\end{eqnarray}
The matrix element of the effective measurement operator $M_{00}$ acting on the input qubit spaces $\mathcal{H}_{A_1} \otimes \mathcal{H}_{B_1}$ for input basis vectors $\vert a, b\rangle_{A_1 B_1}$ and $\vert a', b'\rangle_{A_1 B_1}$ is defined by taking the expectation value over the shared state $\vert\psi\rangle_{A_2 B_2}$:
$\langle a, b \vert_{A_1 B_1} M_{00} \vert a', b' \rangle_{A_1 B_1} = \langle \psi \vert_{A_2 B_2} \left[ \langle a, b \vert_{A_1 B_1} (E \otimes F) \vert a', b' \rangle_{A_1 B_1} \right] \vert\psi\rangle_{A_2 B_2}$.
 
Evaluating the inner product over the input spaces $\mathcal{H}_{A_1}$ and $\mathcal{H}_{B_1}$ gives Alice and Bob's block operators acting on their respective resource spaces $\mathcal{H}_{A_2}$ and $\mathcal{H}_{B_2}$:
$$E_{aa'} \equiv \langle a \vert_{A_1} E \vert a' \rangle_{A_1} \quad \text{and} \quad F_{bb'} \equiv \langle b \vert_{B_1} F \vert b' \rangle_{B_1}$$
Substituting these block operators and writing $\vert\psi\rangle$ in its Schmidt basis yields:
\begin{eqnarray}
\langle a, b \vert M_{00} \vert a', b' \rangle &=& \left( \sum_{i=0}^{d-1} \sqrt{c_i} \langle i\vert_{A_2} \langle i\vert_{B_2} \right) (E_{aa'} \otimes F_{bb'})\nonumber\\ &&\left( \sum_{j=0}^{d-1} \sqrt{c_j} \vert j\rangle_{A_2} \vert j\rangle_{B_2} \right)\nonumber\\
&=& \sum_{i=0}^{d-1} \sum_{j=0}^{d-1} \sqrt{c_i c_j} \cdot \langle i \vert_{A_2} E_{aa'} \vert j \rangle_{A_2} \cdot \nonumber\\&&\langle i \vert_{B_2} F_{bb'} \vert j \rangle_{B_2}
\end{eqnarray}
 
Using the identity $\langle i \vert_{B_2} F_{bb'} \vert j \rangle_{B_2} = \langle j \vert_{B_2} F_{bb'}^T \vert i \rangle_{B_2}$ and mapping Bob's basis to Alice's space $\mathcal{H}_{A_2}$:
$$\langle a, b \vert M_{00} \vert a', b' \rangle = \sum_{i=0}^{d-1} \sum_{j=0}^{d-1} \sqrt{c_i c_j} \, \langle i \vert_{A_2} E_{aa'} \vert j \rangle_{A_2} \, \langle j \vert_{A_2} F_{bb'}^T \vert i \rangle_{A_2}$$
 
Because the Schmidt matrix $C$ is diagonal in this basis ($C \vert j\rangle = \sqrt{c_j} \vert j\rangle$ and $\langle i\vert C = \sqrt{c_i} \langle i\vert$), we group the scalars:
$$= \sum_{i=0}^{d-1} \sum_{j=0}^{d-1} \langle i \vert_{A_2} (C E_{aa'} C) \vert j \rangle_{A_2} \, \langle j \vert_{A_2} F_{bb'}^T \vert i \rangle_{A_2}$$
Applying the completeness relation $\sum_{j=0}^{d-1} \vert j\rangle\langle j\vert = I$:
\begin{eqnarray}
\langle a, b \vert M_{00} \vert a', b' \rangle &=& \sum_{i=0}^{d-1} \langle i \vert_{A_2} \left[ (C E_{aa'} C) F_{bb'}^T \right] \vert i \rangle_{A_2}\nonumber\\ &=& \text{Tr}_{\mathcal{H}_{A_2}} \left[ E_{aa'} C F_{bb'}^T C \right]    
\end{eqnarray}

Because $E$ and $F$ are valid quantum measurements ($0 \le E \le I$ and $0 \le F \le I$), we have $E^2 \le E$, forcing:
$$E_{01} E_{01}^\dagger \le E_{00} - E_{00}^2, \quad F_{01}^T (F_{01}^T)^\dagger \le F_{11}^T - (F_{11}^T)^2$$
Let $V_A = \text{supp}(E_{00})$ with orthogonal projector $\Pi_A$, and $V_B = \text{supp}(F_{11}^T)$ with orthogonal projector $\Pi_B$. Because $f(x) = x - x^2 \le 1/4$ for $x \in [0,1]$, we bound:
\begin{align}
\label{eq:projector upper bound}
E_{01} E_{01}^\dagger \le \frac{1}{4} \Pi_A, \quad F_{01}^T (F_{01}^T)^\dagger \le \frac{1}{4} \Pi_B
\end{align}
 
The weight of the target Bell state is dictated by the quantum coherence term between $\vert 00\rangle$ and $\vert 11\rangle$:
$$\frac{\lambda}{2} = \langle 0, 0 \vert M_{00} \vert 1, 1 \rangle = \text{Tr}\left[ E_{01} C F_{01}^T C \right]$$
Using trace cyclicity and the Cauchy-Schwarz inequality for the Hilbert--Schmidt inner product, applied to $X=E_{01}^\dagger C$ and $Y=C F_{01}^T$:
$$\frac{\lambda}{2} \le \sqrt{ \text{Tr}\left[ E_{01} E_{01}^\dagger C^2 \right] \text{Tr}\left[ F_{01}^T (F_{01}^T)^\dagger C^2 \right] }$$
Applying \eqref{eq:projector upper bound}:
\begin{eqnarray}
\frac{\lambda}{2} &\le& \sqrt{ \text{Tr}\left[ \left(\frac{1}{4}\Pi_A\right) C^2 \right] \text{Tr}\left[ \left(\frac{1}{4}\Pi_B\right) C^2 \right] } \nonumber\\&=& \frac{1}{4} \sqrt{ \text{Tr}[\Pi_A C^2] \text{Tr}[\Pi_B C^2] }    
\end{eqnarray}

Let us define the spectral weights $P_A \equiv \text{Tr}\left[ \Pi_A C^2 \right]$ and $P_B \equiv \text{Tr}\left[ \Pi_B C^2 \right]$. To bound $P_A + P_B$, note that the zero-error condition for anti-correlated inputs requires:
$$\langle 0, 1 \vert M_{00} \vert 0, 1 \rangle = \text{Tr}\left[ E_{00} C F_{11}^T C \right] = 0$$
Since $E_{00} \ge 0$ and $C F_{11}^T C \ge 0$, their support subspaces must be orthogonal: $V_A \perp \tilde{V}_B$, where $\tilde{V}_B = \text{supp}(C F_{11}^T C)$ with projector $\Pi_{\tilde{B}}$. Thus, $\Pi_A + \Pi_{\tilde{B}} \le I$.
 
Since $C \Pi_B$ maps into $\tilde{V}_B$, we have $\Pi_{\tilde{B}} C \Pi_B = C \Pi_B$. Thus:
$$P_B = \text{Tr}\left[ \Pi_B C^2 \Pi_B \right] = \text{Tr}\left[ \Pi_B (C \Pi_{\tilde{B}} C) \Pi_B \right] \le \text{Tr}\left[ \Pi_{\tilde{B}} C^2 \right]$$
Summing the weights gives:
\begin{eqnarray}
    P_A + P_B \le \text{Tr}[\Pi_A C^2] + \text{Tr}[\Pi_{\tilde{B}} C^2] &=& \text{Tr}[(\Pi_A + \Pi_{\tilde{B}}) C^2]\nonumber\\ &\le& \text{Tr}[I C^2] = 1
\end{eqnarray}
By the arithmetic-geometric mean inequality, $P_A P_B \le \frac{1}{4}$. Substituting this back yields:
$$\frac{\lambda}{2} \le \frac{1}{4} \sqrt{P_A P_B} \le \frac{1}{4} \sqrt{\frac{1}{4}} = \frac{1}{8} \implies \lambda \le \frac{1}{4}.$$
Tightness is shown by the protocol of Theorem~\ref{thm:PR-sim}: with a shared $\Phi^+$ and local Bell measurements, the outcome pair $r=s=00$ has effective operator $\frac14\Phi^+_{AB}$ [Eq.~\eqref{eq:Prs}].
\end{proof}
 
\section{Proof of Lemma~\ref{lem:chsh-abort}}\label{app:chsh}
 
By Naimark's dilation theorem, each POVM can be realized as a projective measurement on the party's system together with a local ancilla. We may therefore assume that Alice's measurements are given by orthogonal projectors $P^x_0,P^x_1,P^x_\perp$ with $\sum_kP^x_k=\mathbb{I}$, and Bob's by $Q^y_0,Q^y_1,Q^y_\perp$. Since each ancilla stays in its own laboratory, Alice's projectors commute with Bob's.
 
Let $P^x_d=P^x_0+P^x_1$ and $A_x=P^x_0-P^x_1$ denote the projector onto Alice's answers and her answer observable, and define $Q^y_d$ and $B_y$ for Bob in the same way. Since $P^x_0P^x_1=0$, we have $A_x^2=P^x_d$ and $B_y^2=Q^y_d$. Expanding the products,
\begin{align}
P^x_dQ^y_d+A_xB_y&=2\left(P^x_0Q^y_0+P^x_1Q^y_1\right),\nonumber\\
P^x_dQ^y_d-A_xB_y&=2\left(P^x_0Q^y_1+P^x_1Q^y_0\right),
\end{align}
which are twice the projectors onto the events that both parties answer and agree, and that both answer and disagree. The CHSH condition requires agreement unless $x=y=1$, so $P(dd\wedge\mathrm{win}\mid x,y)=\frac12\langle P^x_dQ^y_d+(-1)^{xy}A_xB_y\rangle$, and averaging over the inputs,
\begin{equation}\label{eq:app-P}
P(dd\wedge\mathrm{win})=\frac18\Big\langle\sum_{x,y}P^x_dQ^y_d+C\Big\rangle,
\end{equation}
where $C=A_0B_0+A_0B_1+A_1B_0-A_1B_1$ is the usual CHSH operator.
 
We bound the two terms separately. For the CHSH operator we use the familiar sum-of-squares argument, with the difference that $A_x^2$ and $B_y^2$ are now projectors rather than the identity. Let $C_\pm=\frac{1}{\sqrt2}(B_0\pm B_1)$. These operators are Hermitian and commute with $A_0$ and $A_1$, so
\begin{align}
0&\le(A_0-C_+)^2+(A_1-C_-)^2\nonumber\\
&=A_0^2+A_1^2+C_+^2+C_-^2-2A_0C_+-2A_1C_-.
\end{align}
The cross terms cancel in $C_+^2+C_-^2=B_0^2+B_1^2$, and $2A_0C_++2A_1C_-=\sqrt2\,C$. Using $A_x^2=P^x_d$ and $B_y^2=Q^y_d$, we obtain
\begin{equation}\label{eq:app-C}
C\le\frac{1}{\sqrt2}\Big(\sum_xP^x_d+\sum_yQ^y_d\Big).
\end{equation}
For the first term, note that for commuting projectors $P$ and $Q$, $P+Q-2PQ=P(\mathbb{I}-Q)+(\mathbb{I}-P)Q\ge0$, so that $PQ\le\frac12(P+Q)$. Applying this to the four pairs $(x,y)$ gives
\begin{equation}\label{eq:app-PQ}
\sum_{x,y}P^x_dQ^y_d\le\sum_xP^x_d+\sum_yQ^y_d .
\end{equation}
 
Inserting Eqs.~\eqref{eq:app-C} and \eqref{eq:app-PQ} into Eq.~\eqref{eq:app-P}, and using $\langle\sum_xP^x_d\rangle=2P_A(d)$ and $\langle\sum_yQ^y_d\rangle=2P_B(d)$, we arrive at
\begin{align}
P(dd\wedge\mathrm{win})&\le\frac14\Big(1+\frac{1}{\sqrt2}\Big)\left[P_A(d)+P_B(d)\right]\nonumber\\
&=\cos^2(\pi/8)\cdot\tfrac12\left[P_A(d)+P_B(d)\right],
\end{align}
since $\cos^2(\pi/8)=\frac12(1+\frac{1}{\sqrt2})$. \hfill$\blacksquare$
 
\section{Properties of the biased singlet detector}\label{app:detector}
 
All operators are block diagonal with respect to $\mathrm{span}\{\ket{00},\ket{11}\}$ and $\mathrm{span}\{\ket{01},\ket{10}\}$.
 
\emph{(i) POVM.} For $0\le t\le1$, $M_{00}(t)$ and $M_{11}(t)$ are sums of positive operators, and $M_{01}(t)$, $M_{10}(t)$ are rank one. In the basis $\{\ket{01},\ket{10}\}$,
\begin{equation}
\proj{w_{01}}+\proj{w_{10}}=\begin{pmatrix}2+2t^2&-2(1-t^2)\\-2(1-t^2)&2+2t^2\end{pmatrix},
\end{equation}
so $M_{01}+M_{10}=t^2\Psi^++\Psi^-$. Moreover, $M_{00}+M_{11}=\proj{00}+\proj{11}+(1-t^2)\Psi^+$, and the four elements sum to $\mathbb{I}$.
 
\emph{(ii) No-signaling.} On $\mathrm{span}\{\ket{00},\ket{11}\}$, $M_{00}+M_{01}$ equals $\mathrm{diag}(\frac{1+t}{2},\frac{1-t}{2})$. On $\mathrm{span}\{\ket{01},\ket{10}\}$,
\begin{equation}
\tfrac{1-t^2}{4}\begin{pmatrix}1&1\\1&1\end{pmatrix}+\tfrac14\begin{pmatrix}(1+t)^2&-(1-t^2)\\-(1-t^2)&(1-t)^2\end{pmatrix}=\begin{pmatrix}\frac{1+t}{2}&0\\0&\frac{1-t}{2}\end{pmatrix}.
\end{equation}
Together, $M_{00}+M_{01}=\frac12(\mathbb{I}+tZ)\ox\mathbb{I}$. The remaining marginals follow in the same way.
 
\emph{(iii) Witness value.} The even-parity element $M_{00}+M_{11}$ is orthogonal to $\Psi^-$, so $\Tr[(M_{00}+M_{11})\Omega_0]=\Tr[M_{00}+M_{11}]=3-t^2$, while $\Tr[(M_{01}+M_{10})\Omega_1]=1$. Hence $S=\frac14(4-t^2)=1-\frac{t^2}{4}$. From (ii), $P^Z_A=P^Z_B=\frac{1+t}{2}$, so $T=t$.

\bibliography{ref}
 
\end{document}